\PassOptionsToPackage{hyphens}{url}
\PassOptionsToPackage{dvipsnames}{xcolor}
\documentclass[sigconf, screen, nonacm]{acmart}

\setcopyright{none}

\usepackage{amsmath}
\usepackage{algorithmic}
\usepackage{graphicx}
\usepackage{textcomp}
\usepackage{xcolor}
\usepackage{fancyhdr}
\usepackage{booktabs}
\usepackage{listings}
\usepackage{enumitem}
\usepackage{tikz}
\usepackage{soul}

\definecolor{codegray}{rgb}{0.5,0.5,0.5}
\definecolor{codepurple}{rgb}{0.58,0,0.82}
\definecolor{backcolour}{rgb}{0.95,0.95,0.92}

\lstdefinestyle{CStyle}{
    backgroundcolor=\color{white},
    commentstyle=\color{codegray}\itshape,
    keywordstyle=\color{blue}\bfseries,
    numberstyle=\tiny\color{codegray},
    stringstyle=\color{codepurple},
    basicstyle=\ttfamily\footnotesize,
    breakatwhitespace=false,
    breaklines=true,
    captionpos=b,
    keepspaces=true,
    numbers=left,
    numbersep=8pt,
    showspaces=false,
    showstringspaces=false,
    showtabs=false,
    tabsize=4,
    language=C
}

\newcommand*\circled[1]{\tikz[baseline=(char.base)]{
            \node[shape=circle,draw,inner sep=0.4pt] (char) {#1};}}

\newcommand{\arch}{Accordion}
\newcommand{\system}{Accordion}

\begin{document}

\title{All Roads Lead to Radix: Boosting Address Translation Locality with Accordion Page Tables}

\author{Nevena Stojkovic}
\affiliation{
  \institution{Stanford University}
  \city{Stanford}
  \state{CA}
  \country{USA}
}

\author{Kaiyang Zhao}
\affiliation{
  \institution{Carnegie Mellon University}
  \city{Pittsburgh}
  \state{PA}
  \country{USA}
}

\author{Eliot Solomon}
\affiliation{
  \institution{Carnegie Mellon University}
  \city{Pittsburgh}
  \state{PA}
  \country{USA}
}

\author{Patrick Coppock}
\affiliation{
  \institution{Carnegie Mellon University}
  \city{Pittsburgh}
  \state{PA}
  \country{USA}
}

\author{Dimitrios Skarlatos}
\affiliation{
  \institution{Carnegie Mellon University}
  \city{Pittsburgh}
  \state{PA}
  \country{USA}
}

\renewcommand{\shortauthors}{Nevena Stojkovic, Kaiyang Zhao, Eliot Solomon, Patrick Coppock, Dimitrios Skarlatos}

\begin{abstract}
The rapid growth of datacenter memory capacity and the rise of memory-intensive workloads have amplified the cost of virtual memory translation. The need for fast address translation has pushed the research community to
redesign
the virtual memory subsystem across OS and hardware. Yet, the disruptive nature of these proposals has hindered their adoption in real processors.
Additionally, a common idea in many optimizations is to exploit physical contiguity, through huge pages for data or through contiguous page table structures like hashed page tables. Unfortunately, large contiguous regions are scarce in production servers. On the other hand, small pockets of contiguity, a few 10s KB, are reliably abundant.

We propose \arch{}, a novel page table architecture that surgically enhances radix-based address translation by harnessing these small, contiguous regions at page table allocation time.
\arch{} allocates variable-sized page tables that dynamically leverage available contiguity. It allows each page table level to cover significantly more entries of the lower levels, particularly at leaves,
 expanding their effective coverage and boosting locality.
To translate the gains of page table organization
into performance, \arch{} introduces a novel page walk cache (PWC).
It leverages the expanded coverage to shrink the number of required cache entries and
reduce translation overhead.

We prototype the OS support for \arch{} in Linux and evaluate it
via full-system hardware simulation. Across a range of workloads, \arch{} reduces address translation overhead by 41\%, yielding an average 1.13$\times$ speedup over radix page tables.

\end{abstract}

\maketitle

\section{Introduction}

The rapid growth of datacenter memory capacity,
along with a surge in memory-intensive workloads, has pushed virtual memory translation to the forefront as a critical performance bottleneck. In response, CPU vendors have spent more than a decade expanding TLB and page walk cache capacities in an
architectural arms race.
Yet these efforts are falling short. Production studies from Google and Meta attribute $\approx$20\% of execution cycles to page walks~\cite{galloc2,contiguitas}. The problem is
worsening, due to three compounding factors: (i) fundamental limits on TLB scaling that have pushed access latencies past L2 cache speeds~\cite{skylakeTiming}, (ii) the emergence of TB-scale memory enabled by technologies like CXL~\cite{samsungCXL,nvm2}, and (iii) the growing dominance of memory-intensive workloads.

A large body of prior work has sought to mitigate translation overhead~\cite{superpages, Bhattacharjee:2011,Basu:2013, Bhattacharjee:2010,Cox:2017,Bhattacharjee:2013:LMM, 10.1145/3503222.3507718,Pham:2012,gandhi:2014,Karakostas:2015,x86virt,OSVMs,1430629,Bhargava:2008, Barr2010TranslationCS, Ahn:2012,dall:2014, Pham:2015, Alam:2017, Yaniv:2016:HDC,Barr:2011, Ryoo:2017,Haria:2018, asap,agiletlb,morrigan, Panwar:2019,galloc2, mecpt, 9138961, ecpt, necpt,contiguitas,Bhattacharjee:2017,ducati, dmt24, utopia, victima,10764596,extmem}.
One research thrust targets physical memory contiguity: aligning large virtual memory regions with equally large contiguous physical regions to reduce the number of translations through huge pages or range mappings~\cite{Basu:2013, gandhi:2014,Karakostas:2015, Gandhi:2016, karakostas:2016, Alverti:2020, Pham:2012,10764596,contiguitas, dmt24}. This strategy hinges on the availability of
large contiguous physical memory regions which are increasingly scarce in fragmented datacenter environments~\cite{contiguitas}.

Another research thrust
revisits the translation data structure itself, exploring hashed page tables as an alternative to radix trees~\cite{superpages,Jacob:1998,Yaniv:2016:HDC,ecpt,necpt,Huck:1993,Dougan:1999,ibm_power9}. Early implementations suffered from practical limitations, but recent designs have demonstrated their viability at scale~\cite{Yaniv:2016:HDC,ecpt,necpt,mecpt}. Hashed tables sidestep serial walks by issuing parallel lookups and resolving hash collisions on the fly. However, even state-of-the-art approaches~\cite{ecpt,necpt,mecpt} fall short of eliminating multi-access translation overhead. Instead of reducing memory references, they trade sequential access for parallel access, often increasing traffic and pressure on shared caches. Recent work, LVM~\cite{LVM}, resolves the limitation of hashed page tables with a near-optimal page table structure that relies on a learned virtual memory approach that dynamically learns the distribution of the virtual address space, providing single-access translation.

Despite their promise, these techniques have largely remained research prototypes and have not been integrated into commercial processors. While they offer compelling alternatives to radix page tables in terms of performance, they demand deep changes across the OS and hardware stack. Realizing these designs in practice would require hardware vendors to overhaul existing radix-based translation mechanisms and drive corresponding upstream modifications in major operating systems such as Linux and Windows. This is a costly and risky endeavor, hindering adoption.

A unifying theme behind both thrusts is to exploit \emph{physical contiguity}:
either with huge pages and range translations, or with
contiguous page table structure.
For example, hashed page tables~\cite{ecpt} require contiguity for the entire backing table, and LVM~\cite{LVM} requires contiguous gapped page tables.
Unfortunately, large contiguous regions are scarce in production servers.
Still, not all hope is lost: \emph{small pockets of contiguity}, 32–512 KB, are reliably abundant~\cite{contiguitas}.

In this paper, we introduce \emph{\arch{}}, a novel page table architecture that surgically enhances radix-based translation by dynamically exploiting small, plentiful contiguous regions at page table allocation time. Rather than relying on fixed-size 4KB page table blocks, \arch{} allocates \emph{variable-sized} page tables that adapt to contiguity the system can provide.
This enables each page table level to span far more tables of the lower levels, particularly at the leaves,  widening coverage and improving locality.

A central challenge is exposing this structural information to hardware. To address it, we explore the design space between strict, uniform page table allocation and  flexible layouts. The outcome is a minimal, practical mechanism: page table entries, enriched with compact allocation-size metadata, are paired with a new page walk cache (PWC) that leverages this metadata to capitalize on the expanded coverage. The resulting PWC design reduces the required number of cache entries and sharply cuts translation overhead.

We prototype the OS support for \arch{} in Linux and evaluate it using real-system experiments and full-system simulation. Across workloads, \arch{} reduces address translation overhead by 41\%, yielding an average 1.13$\times$ speedup over radix page tables.

In summary, the contributions of this paper are:

\begin{itemize}[leftmargin=*]
    \item \arch{}, a novel page table architecture that leverages physically contiguous memory regions to improve locality and expand page-walk coverage.
    \item A Linux prototype of \arch{} OS support, along with two \arch{} hardware designs that span the space between rigid and flexible page table allocation strategies.
    \item A detailed evaluation of \arch{} with real-system experiments, full-system simulation, hardware area and power analysis, and  comparison against  state-of-the-art designs.
\end{itemize}

\section{Background and Motivation}
\label{sec:back}

\noindent \textbf{Radix Page Tables.}
Modern processors translate virtual to physical addresses by walking a
hierarchical radix tree from its root to a leaf. A virtual address splits into a
page offset and a virtual page number (VPN), and the VPN is partitioned into one
index per level. At each level the hardware uses that index to select an entry
pointing to the next-level table, until a leaf entry identifies the physical page
holding the data.
In x86-64 the tree has four levels: the Page Global Directory (PGD), Page Upper
Directory (PUD), Page Middle Directory (PMD), and Page Table Entry (PTE).
Each level is a 4KB page of 512 eight-byte entries selected by a 9-bit index. The
walk descends level by level and, at the terminal PTE, inserts the translation
into the TLB and forms the physical address from the PTE's page number and the
offset.
Translating one address takes up to four dependent, \emph{sequential} memory
references, and newer designs add a fifth level~\cite{intel-5l} that raises the
worst-case cost. To reduce it, systems support large pages, e.g., a PMD-level
entry maps a 2MB page and bypasses the PTE level.

\vspace{2pt}
\noindent \textbf{Page Walk Caches.}
To reduce page walk latency,  processors integrate Page Walk Caches (PWCs). PWCs store recently accessed intermediate page table entries, those from the \emph{PGD}, \emph{PUD}, and \emph{PMD} levels, but not the final PTEs ~\cite{Barr2010TranslationCS,Bhargava:2008,Bhattacharjee:2013:LMM,Ahn:2012}. When a TLB miss occurs, the hardware walker probes the PWCs before issuing any requests to the cache hierarchy or memory. If a matching entry is found, the walker resumes translation from that level, bypassing the upper levels.
By capturing locality in higher levels of the tree, PWCs reduce the number of memory references during address translation.

\begin{figure}[t]
\vspace{0mm}
    \centering
    \includegraphics[width=1\linewidth]{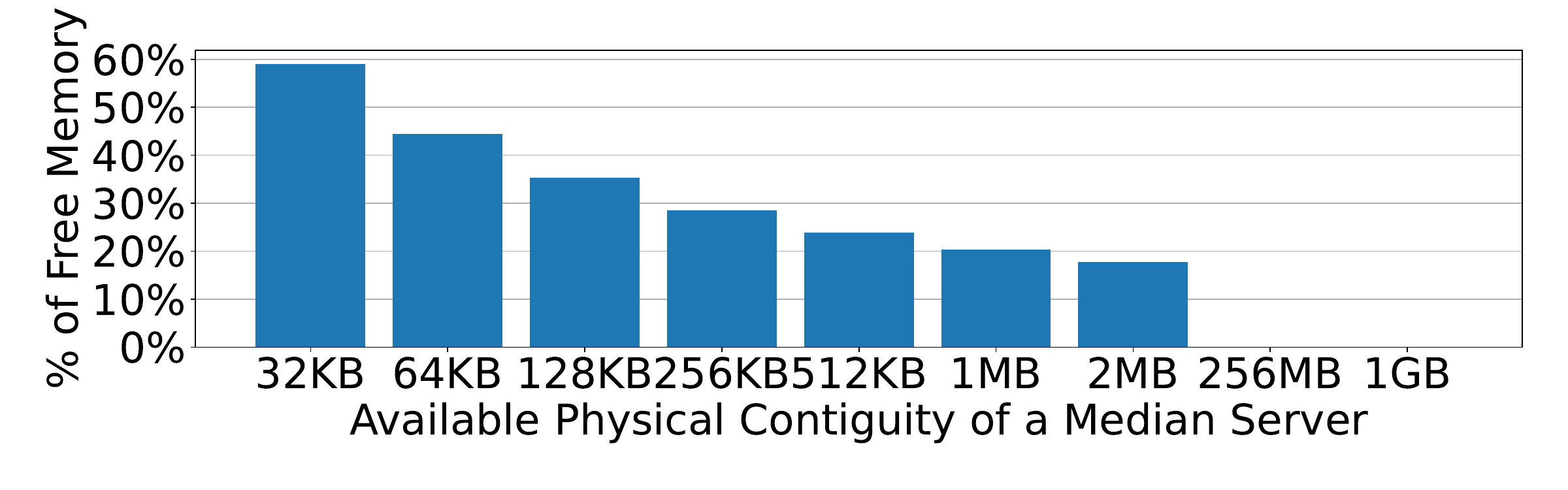}
    \caption{\color{black} Available physical contiguity of a median server in Meta's production datacenters, as profiled by LVM~\cite{LVM}.\color{black}}
    \label{fig:profiling-fragmentation}
\end{figure}

\vspace{2pt}
\noindent \textbf{Alternative Page Table Designs.}
With hashed page tables (HPTs)~\cite{superpages,Jacob:1998,Yaniv:2016:HDC,ecpt,necpt,Huck:1993,Dougan:1999,ibm_power9,Gray:2005}, a hash function maps VPNs directly to entries, enabling single-access translation when collisions do not occur.
HPTs face
challenges~\cite{Barr2010TranslationCS,Yaniv:2016:HDC}:
hash collisions, lack of support for dynamic resizing and multi-page-sizes, and poor cache locality due to entry scattering.
PTE entry clustering reduced some locality issues,
 but other limitations remained~\cite{Yaniv:2016:HDC}.

Elastic cuckoo page tables (ECPTs)~\cite{ecpt,necpt,mecpt} further address HPT shortcomings with a dynamically resizable, $d$-ary cuckoo hash table~\cite{Pagh:2004,dcuckoo} that supports parallel lookups.
This design improves performance,
but translation issues multiple \emph{parallel} memory accesses, trading sequential latency for extra memory traffic and cache pressure.
Supporting multiple page sizes adds cost as ECPTs maintain separate tables for each size.
Like traditional HPTs, ECPTs depend on contiguous physical allocation for their backing tables~\cite{mecpt}.

Learned Virtual Memory (LVM)~\cite{LVM}, replaces fixed hash functions with a learned index model.
Lightweight models predict the location of a  mapping by learning the structure of the virtual address space.
Models
index into the backing store gapped page tables
which need to be physically contiguous.

While effective, these designs represent  departures from conventional radix-based translation and require substantial changes to hardware and OS, hindering adoption.
We  aim to accelerate traditional radix page walks while avoiding intrusive modifications to existing hardware-software interfaces.

\begin{figure*}[t]
\centering
\includegraphics[width=\linewidth]{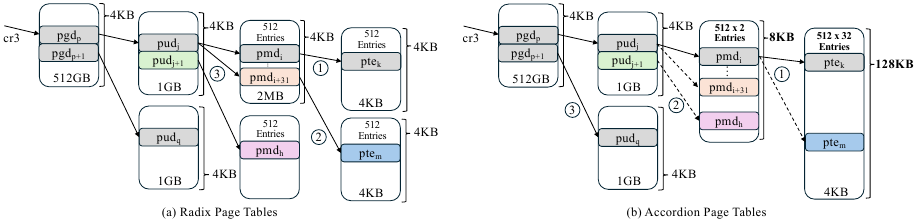}
\caption{High-level contrast between (a) radix page tables, which use fixed 4KB allocations, and (b) Accordion Page Tables, which allocate each table at a variable contiguous size to increase coverage and enhance page-walk locality.}
\label{fig:highlevel}
\end{figure*}

\vspace{1pt}
\noindent \textbf{Memory Fragmentation in Production.}
\color{black}
Physical memory contiguity refers to free ranges of the physical address
space that can be allocated as a single contiguous unit. Virtual memory
systems have long exploited contiguity to reduce translation overhead.
Huge pages map a larger range of virtual addresses with a single
translation entry, relieving TLB pressure, while ECPT~\cite{ecpt} and
LVM~\cite{LVM} use contiguity to back the page table itself. However,
contiguity is scarce in datacenters due to
fragmentation~\cite{LVM,contiguitas}.

Figure~\ref{fig:profiling-fragmentation} shows production measurements
reported by LVM~\cite{LVM}, which profiled the free physical memory of
servers in Meta's datacenters. For a median server, the figure shows
the fraction of free memory that resides in free blocks of at least a
given size. Only 18\% of free memory resides in 2MB blocks, while 59\%
resides in blocks of 32KB or larger. Thus, servers retain substantial
physical contiguity, concentrated below 2MB and primarily between 32KB
and 512KB. Fragmentation also varies widely across servers: in another
production study~\cite{contiguitas}, 23\% of servers have no 2MB
contiguity at all. A page-table design intended for production
deployment must therefore accommodate a wide range of contiguity levels.

Prior translation schemes are poorly matched to this distribution.
Huge pages and page-table designs such as ECPT~\cite{ecpt} and
FPT~\cite{10.1145/3503222.3507718} derive their benefit from contiguous
regions of 2MB or larger, and they revert to 4KB base-page behavior on
servers where 2MB blocks are scarce or absent. The mid-sized blocks that
account for most of the contiguous free memory thus remain unexploited.
\arch{} is the first page-table design to target this intermediate
contiguity directly. It exploits whatever contiguity a server offers,
from 32KB blocks up to 2MB, to reduce the cost of address translation.
\color{black}

\section{Design of \arch{}}
\label{sec:design}

To address these challenges, we propose \emph{\arch{} page tables}. Accordion reduces address translation cost by exploiting available and dynamic physical memory contiguity to allocate variable-sized page table regions, while introducing minimal changes to existing radix page table software and hardware.

Figure~\ref{fig:highlevel}
highlights the
differences in radix page tables and \arch{}.
Figure~\ref{fig:highlevel}(a) shows radix,
page tables, which split a virtual address into fixed-size bit fields, one per level. Each field indexes a 4KB page table page whose entry points to the next-level table or stores the final translation. A key limitation
is that each entry provides extremely limited coverage.

For example, in Step~\circled{1} of Figure~\ref{fig:highlevel}(a), \textit{pmd$_i$} maps to a single 4KB PTE page containing 512 entries.
Adjacent PMD entries such as \textit{pmd$_{i}$} and \textit{pmd$_{i+1}$} point to entirely different PTE pages (Step~\circled{2}) despite their proximity in the virtual address space.
The same fragmentation occurs at higher levels, e.g., at the PUD layer in Step~\circled{3}.

This rigid organization is a fundamental challenge in
radix page tables.
The number of page table pages required to cover a given region of the virtual address space increases drastically closer to the leaf nodes: by a factor of 512$\times$ per level.
Hence, adjacent virtual pages of adjacent page table entries are scattered
across different physical addresses, causing poor spatial locality.
Specifically, hardware page walk caches (PWCs) observe high miss rates, particularly at lower levels, which leads to increased translation latency.

\arch{} addresses this challenge at its core by exploiting physical contiguity among
page table pages. As shown in Figure~\ref{fig:highlevel}(b), the key idea is to allocate page table pages contiguously whenever possible. This allows each table to span multiple consecutive 4KB physical pages.
Treating these physically contiguous regions as a single logical table increases the coverage of parent entries in the tree,
improving spatial locality and reducing pointer chasing.

Step~\circled{1} in Figure~\ref{fig:highlevel}(b) shows a 128KB PTE table in \arch{}, which allows \textit{pmd$_i$} to cover $512 \times 32$ PTEs. Similarly, Step~\circled{2} shows an 8KB PMD table.
In general, \arch{} can dynamically choose any allocation size,
from 4KB up to large
regions for any level.

Page table allocation is
behind the virtual memory subsystem. Increasing the physical allocation of page table pages does not restrict the page sizes for applications. An application may continue to use any page size (4KB, 2MB, 1GB), even if its page table structures expand into larger contiguous regions.

\arch{} must address several challenges.
First, software and hardware must traverse page tables of varying allocation sizes: the indexing bits are not  fixed and can vary dynamically. Second, software must communicate the allocation size to hardware efficiently, without introducing extra metadata overheads. Third, the PWC must dynamically identify the coverage of each entry so that it can maximize locality benefits without increasing page walk overheads. Finally, OS must allocate page tables
based on available contiguity.

\subsection{\arch{} Page Table (PT) Organization}

\arch{} generalizes the conventional radix walk to support mixed-size page tables.
Each level of the page table hierarchy can occupy a contiguous region of size
$2^n \times 4KB$. Following the fragmentation analysis in \S\ref{sec:back}, \arch{} supports $n \in [0, 9]$, i.e., from 4KB to 2MB.

To expose this information to the page walk procedure, the size of each page table is specified by a small metadata field, called the allocation \textit{Order} bits or \emph{OB}.
Formally, a region of level L has a size of $4KB \times 2^{OB}$, where \emph{OB} ranges from 0 to 9. An \emph{OB} value of 0 denotes a 4KB table, while an \emph{OB} value of 2 denotes a 16KB page table page, or in other words, a contiguous region of 2048 page table entries.
This encoding allows the walker to efficiently determine
the size
of the next-level
region. Hence, \arch{} can represent traditional radix page tables with all entries having a size of OB equal to zero.

Due to the \arch{}'s dynamic sizes, the page walk needs to identify the correct indexing procedure on the fly based on the allocation size.
There are multiple points in the design space that differ in the location where the OB field is stored and how it is utilized during the page walk.
We offer two variants of \arch{} page tables:
\textit{grandparent} and \textit{parent placement},
which span the hardware–software tradeoff space: the former simplifies PWC lookup and integrates more easily into existing pipelines at the cost of coarser allocation, while the latter enables finer-grained contiguity and higher performance with modestly more complex lookup logic.

We refer to the target page table as the child, with the parent being one level higher, and the grandparent two levels higher. If the target is the PTE level, then the PTE level is the child, the PMD level the parent, and the PUD level the grandparent.

\subsection{Accordion Page Walk Cache Challenges}

A key challenge in \arch{} PWC is to enable efficient lookups without relying on variable indexing structures that depend on the dynamically allocated size of page tables.
Our goal is to augment the existing PWC structures at each level for simple and fast lookup operations while using the allocation size information to increase the locality of entries.
The variable size of page tables complicates this goal: variable page table allocations demand variable-size tags.

Consider two addresses,
\emph{A} and \emph{B}, that fall into adjacent 4KB page tables. In a conventional PWC, each page table’s base address is independently cached, so
\emph{A} and \emph{B} would map to two separate entries. However, in \arch{}, we aim for both
\emph{A} and
\emph{B} to hit in the same cache entry whenever their page tables belong to the same contiguous table. Achieving this goal requires a lookup mechanism that can recognize variable-sized page tables and share a single base address entry in the PWC.

We focus our discussion on the PMD and PMD-PWC, but the same design applies to all levels.  Each PWC entry can now store the base address of a larger PTE table and hence provide coverage for multiple 4KB tables.
In other words, each cached entry represents the first page table in a contiguous region, serving as the canonical base for that table.
For instance, for a 128KB page table page, its parent entry covers 32 consecutive PTE tables. Here, \textit{a single PWC entry now covers 16,384 PTEs instead of 512, a factor of 32$\times$ increase in coverage,}  significantly improving the hit rate of the PWC.

\subsection{Accordion PT with Grandparent Placement}
\label{sec:grandparent}
\begin{figure}[t]
    \centering
    \includegraphics[width=1\linewidth]{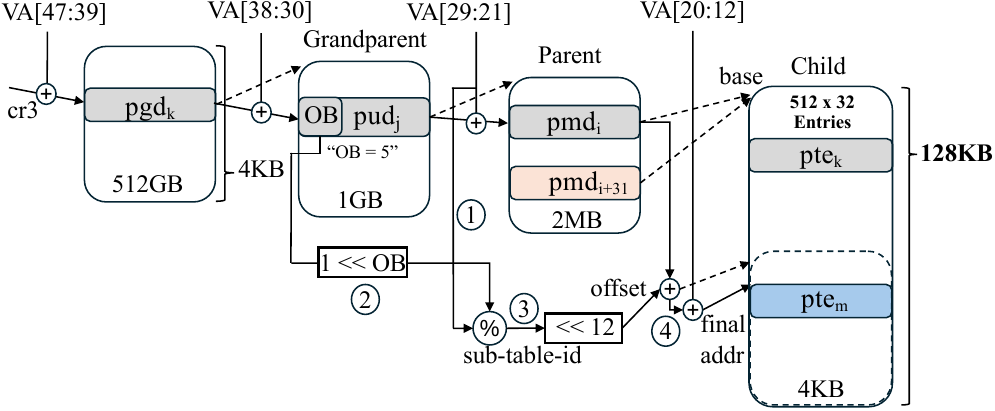}
    \caption{\arch{} page table with \emph{grandparent placement}. The Order field (OB) is stored in the \emph{grandparent pud} entry.}
    \label{fig:pwopt2}
\end{figure}

In the first variant, \emph{grandparent placement},
the \emph{OB} field is stored in the grandparent entry of the target page table. In this design, the \emph{OB} size applies uniformly to all children under a given parent table. For example, if a PUD entry, $pud_j$, has $OB = 5$, then $pmd$ entries within the PMD table pointed to by $pud_j$ all refer to the same PTE page table region of size 128KB.
Figure~\ref{fig:pwopt2} illustrates the design.

This
uniformity
simplifies  \arch{} page table structure and the walk procedure.
Page table entries within the parent level are uniformly grouped based on the OB field: a group of $2^{OB}$ entries points to the same $4KB \times 2^{OB}$ child page table.
For example, $OB = 5$ at the grandparent entry $pud_j$ produces a PMD parent table with aligned groups of $pmd_i \:...\: pmd_{i+31}$ entries, all mapping to the same 128KB PTE region.
Since each parent table is divided into equal-sized regions, the start of every region can be computed directly instead of being stored explicitly, eliminating the need for additional metadata and simplifying the walk procedure.

Figure~\ref{fig:pwopt2} illustrates
the page table walk procedure with grandparent placement.
In the following, we will focus on the part of the walk starting from the PMD level.

In Step~\circled{1}, the walker extracts the parent index, \emph{i}, from the virtual address bits VA[29:21].
\(i\),
identifies the PMD entry that points to
the base of
the 128 KB page table region.

In Step~\circled{2}, the walker reads the \emph{OB} value from the $pud_j$ (\(OB = 5\)) and determines that the region contains \(2^{OB} = 32\) sub-tables.
Each sub-table corresponds to a 4KB PTE page, and the 32 pages
are contiguous in physical memory.

In Step~\circled{3}, the walker computes which sub-table within the region the current address maps to:
\[
\textit{sub\_table\_id} = i \bmod 2^{OB}.
\]
This value indicates the position of the PTE table inside the 128KB page table. For example, if \(\textit{sub\_table\_id} = 7\), the walker selects the eighth 4KB PTE table.
To find the byte offset from the start of the region, the walker multiplies this index by 4096, as each PTE table has 512 entries of 8B each:
\[
\textit{offset} = \textit{sub\_table\_id} \times 4096.
\]

In Step~\circled{4}, the walker adds this offset to the region’s base address to get the correct PTE sub-table's physical address.
Within that 4KB sub-table, the walker uses the next set of VA bits, VA[20:12], to index into the
8-byte PTE entry:
\[
\textit{final\_addr} = \textit{base} + (\textit{sub\_table\_id} \times 4096) + (\textit{VA[20:12]} \times 8).
\]

\subsection{\arch{} PWC for Grandparent Placement}
\label{sec:pwc_design}

The advantage of the grandparent placement is that it simplifies PWC lookups, since the walker knows the size of the contiguous region encompassing the target page table in advance.
On a page walk,
\arch{} determines the required table size and indexing before accessing the parent entry.

\begin{figure}[t]
    \vspace{0mm}
    \centering
    \includegraphics[width=1\linewidth]{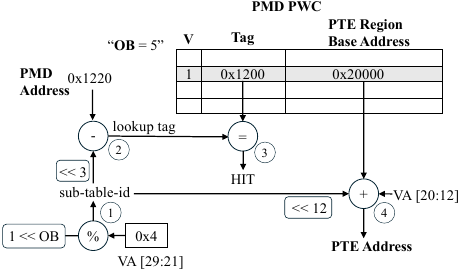}
    \caption{PWC in Accordion with \emph{Grandparent} placement.}
    \label{fig:pwcdesign-grandparent}
\end{figure}

Figure~\ref{fig:pwcdesign-grandparent} shows the organization of the proposed PWC design for the grandparent placement scheme. As most PWCs assume fully-associative caches, we will focus on such an organization. However, other organizations, i.e., direct-mapped and set-associative caches, follow the same principles.

In grandparent placement, the lookup procedure is simplified since all child page tables under a given parent share the same allocation order. During a lookup, the \emph{OB}, fetched with the grandparent entry, is used to compute the lookup tag, which is then compared against the tag stored in the PWC.
Intuitively, the tag in the PWC is the first entry of a parent page table that points to  a given region in the target page table.

Concretely, the hardware first computes the \emph{sub-table ID}, which identifies the 4KB sub-table corresponding to the target entry within the larger, contiguous allocation. This computation requires only simple arithmetic: shifting by the \emph{OB} value and taking a modulo of the VA[29:21]. This operation is illustrated in Step \circled{1} of Figure \ref{fig:pwcdesign-grandparent}:
\[
\textit{sub\_table\_id} =  \textit{VA[29:21]} \bmod 2^{OB}
\]
The final lookup tag is computed by subtracting the \textit{sub\_table\_id} multiplied by 8 (since each page table entry is 8 bytes) from the PMD address obtained from the PUD-PWC. This operation is illustrated in Step~\circled{2} of Figure~\ref{fig:pwcdesign-grandparent}:
\[
\textit{lookup\_tag} = \textit{PMD Address} - \textit{sub\_table\_id} \times 8,
\]
On a tag hit, in Step~\circled{3}, the PMD-PWC provides the base address of the PTE region. The final step is to calculate the full pte address shown in Step~\circled{4} that combines the sub\_table\_id with the VA[20:12] and the PTE region base address:
\[
\textit{pte\_address} = \textit{base} + (\textit{sub\_table\_id} \times 4096) + (\textit{VA[20:12]} \times 8).
\]

On a miss in the PMD-PWC, the page walk instead uses the PMD address combined with VA[29:21] to fetch the corresponding \textit{pmd} entry. Since all \textit{pmd} entries store the same PTE base address, the same steps as before are used to compute the tag that is then inserted into the PWC.

\subsection{Accordion PT with Parent Placement}

A limitation of this approach is that the OS must  reserve the page table pages for all child nodes under each parent or ensure that the required $4KB \times 2^{OB}$ contiguous region is available at allocation. While dynamic allocation can be feasible under typical fragmentation levels, it can become difficult under severe fragmentation.
Reserving page tables is inexpensive because the tables themselves are small, but doing so increases memory bloat. A more flexible design would instead allow the OS to allocate page tables on demand based on available contiguity and degrade gracefully
when needed.

\label{sec:parent}
\begin{figure}[t]
    \centering
    \includegraphics[width=1\linewidth]{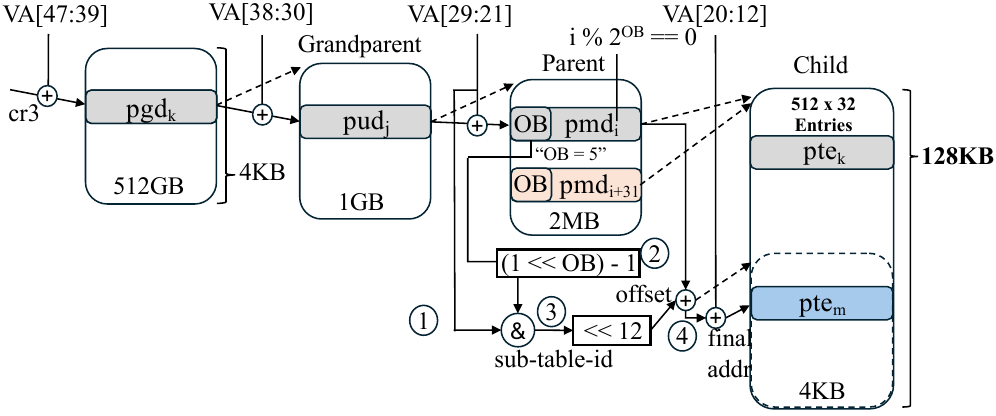}
    \caption{\arch{} page table with \emph{Parent} placement. The Order field (OB) is stored in the \emph{parent pmd} entry.}
    \label{fig:pwopt1}
\end{figure}

To address the limitation of this scheme, we introduce a second variant: \emph{parent placement}. As the name implies, the \emph{OB} field is now stored in the parent entry that points directly to the child region. This design is shown in Figure~\ref{fig:pwopt1}.

This approach enables \arch{} to dynamically configure sub-entries in a parent page to use different allocation sizes. For example, within a PMD table, we may have one set of \textit{pmd}s for a 512KB PTE page, one set for a 256KB page, and two sets for 128KB pages. This flexibility allows the OS to adapt to the fragmentation level without page table reservations or constraints on future allocations.

Here, multiple consecutive parent entries may describe a single contiguous region of child page tables, each of which we refer to as a sub-table. The number of sub-tables in a region is determined by the \emph{OB} field: a region spans \(2^{OB}\) sub-tables.

Ideally, we would like full flexibility during allocation. For example, entries $pmd_1$ to $pmd_3$ could point to a 12KB PTE table. However, such freedom would require additional metadata to identify the starting and ending points of each allocation, which would greatly complicate the design and introduce extra memory accesses to retrieve the metadata.

To simplify
logic for determining which region a given parent entry belongs to, \arch{} leverages a natural alignment constraint on allocations: an allocation containing \(2^{OB}\) sub-tables can only start at an entry whose index  \(I\) satisfies:
\[
I \bmod 2^{OB} = 0.
\]
Equivalently, the region spans entries \([I,\, I + 2^{OB} - 1]\), ensuring that both the starting and ending indices align with allocation boundaries. This alignment property guarantees that the start index of a region can be obtained by zeroing the least significant \emph{OB} bits of the current entry index, removing the need for extra metadata.

Figure~\ref{fig:pwopt1} shows an example page walk with the parent placement in \arch{}.
The example starts from the PMD level (i.e., PTE is the target level, PMD is the parent, and PUD is the grandparent).

In Step~\circled{1}, the page walker uses the parent index $i$, which directly corresponds to the virtual-address bits VA[29:21].
This index identifies the position of the parent entry in the PMD table that points to the PTE table.

In Step~\circled{2}, the walker reads the \emph{OB} value from that parent entry and forms a mask \((1 \ll OB) - 1\), e.g., when \(OB = 5\), the region covers \(2^{OB} = 32\)
tables, and the mask is \emph{0x1F}.

Step~\circled{3} applies this mask to determine which specific PTE sub-table the current address belongs to:
\[
\textit{sub\_table\_id} = i \;\&\; (2^{OB} - 1).
\]
This works because, by construction, every region starts at an index that satisfies \(i \bmod 2^{OB} = 0\).
Therefore, the lowest \emph{OB} bits of $i$ uniquely encode which sub-table within the PTE table is being accessed.
The walker then multiplies this value by 4096 to compute the byte offset from the region’s base:
\[
\textit{offset} = \textit{sub\_table\_id} \times 4096.
\]

Finally, in Step~\circled{4}, the walker adds this offset to the region’s base address to obtain the physical address of the correct PTE sub-table.
Within that 4KB page, the next VPN bits, VA[20:12], are used to select the corresponding 8B PTE entry:
\[
\textit{final\_addr} = \textit{base} + (\textit{sub\_table\_id} \times 4096) + (\textit{VA[20:12]} \times 8).
\]
\noindent \textbf{Example.}
We reached the PMD level in the walk.
VA[47:39], VA[38:30], VA[29:21], and VA[20:12] are $\textit{0x0}$, $\textit{0x1}$, $\textit{0x4}$, $\textit{0x3}$, respectively. The base address of the PMD table is $\textit{0x10000}$.
Hence, the index of the target \emph{pmd} is $\textit{VA[29:21]} = \textit{0x4}$, and its address is $\textit{0x10000} + \textit{0x4} \times \textit{8} = \textit{0x10020}$.
From this address, \arch{} reads that \emph{OB} is $\textit{5}$ and the base address of the PTE region is $\textit{0x100000}$.
This region is of size $2^{OB} \times \textit{4KB} = \textit{128KB}$.
To find the sub-table id for a given address within the PTE region,
\arch{} computes $\textit{VA[29:21]} \:\&\: (2^{OB}-\textit{1})$, which is $\textit{0x4} \:\&\: \textit{0x1F} = \textit{0x4}$.
Thus, we need fifth sub-table in this 128KB PTE region.
The address of the target \emph{pte} is
$\textit{final\_addr} = \textit{base} + (\textit{sub\_table\_id} \times \textit{4096}) + (\textit{VA[20:12]} \times \textit{8})$, which is
$\textit{0x100000} + (\textit{0x4} \times \textit{4096}) + (\textit{0x3} \times \textit{8}) = \textit{0x104018}$.

This design lets each parent entry flexibly encode contiguity while keeping the hardware simple and arithmetic-based.

\subsection{\arch{} PWC for Parent Placement}

\begin{figure}[t]
    \vspace{0mm}
    \centering
    \includegraphics[width=1\linewidth]{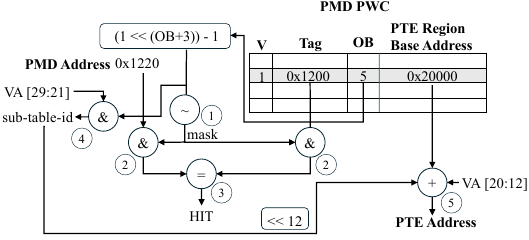}
    \caption{PWC in Accordion with \emph{Parent} placement.}
    \label{fig:pwcdesign-parent}
\end{figure}

In parent placement (Figure~\ref{fig:pwcdesign-parent}), each PWC entry stores the base tag of the contiguous region, and the \emph{OB} value specifying its size (\(2^{OB}\) tables) is obtained from the data associated with that tag.
On a lookup, the PWC compares the queried tag against all stored tags, using an \emph{OB}-aware matching rule.

In Step \circled{1}, we create a mask using the \emph{OB} bits.
The mask removes the last \emph{OB} + 3 bits of an address (extra three bits are for page table entry being 8 bytes).
In Step \circled{2}, we apply the mask to both the queried address and the tag in the PWC.

We compare these obtained values in  Step \circled{3}.
If tags after masking match, the lookup is a hit, since each cached tag represents the base of its contiguous region and the masking inherently ensures that the queried table lies within that region.

On a hit, in Step \circled{4}, we use the least significant \emph{OB} + 3 bits of the pmd entry (VA[29:21]) to find the \emph{sub\_table\_id}.
The final step is the same as in grandparent placement,
i.e., Step~\circled{5} calculates the full pte address by combining the sub-table-id with the VA[20:12] and the PTE base address.

On a miss in the PMD-PWC, the page walk instead uses the PMD address combined with VA[29:21] to fetch the corresponding \textit{pmd} entry. When the pmd entry arrives, the OB bits are used to store the tag in the PWC for later requests.

\vspace{2pt}
\noindent \textbf{Example.}
We reached the PMD level in the walk. VA[47:39], VA[38:30], VA[29:21], and VA[20:12] are $\textit{0x0}$, $\textit{0x1}$, $\textit{0x4}$, $\textit{0x3}$, respectively.
For each entry in the PMD PWC, \arch{} computes the mask as $\sim((1<<(\textit{OB}+3)) - 1)$.
For the highlighted entry of PMD PWC in Figure~\ref{fig:pwcdesign-parent}, this mask is
$\sim((\textit{1}<<(\textit{5}+\textit{3})) - \textit{1}) = \sim(\textit{0xFF})$.
Then, \arch{} applies the mask to both PMD address and the tag from the PWC. In this example, the mask sets the 8 least significant bits to zero.
Hence, after masking, both the PMD address and the tag result in $\textit{0x1200}$.
This signals a hit in the cache, thus, the PTE region base address is read from the cache as $\textit{0x20000}$.
To compute the sub-table id, \arch{} applies the inverse of the mask on the \emph{pmd} entry, as $\textit{VA[29:21]} \:\&\: (\sim \textit{mask})$, which is $\textit{0x4} \:\&\: \textit{0xFF} = \textit{0x4}$.
To get the final \emph{pte} address,
\arch{} computes  $\textit{base} + (\textit{sub\_table\_id} \times 4096) + (\textit{VA[20:12]} \times \textit{8})$,
which is
$\textit{0x20000} + (\textit{0x4} \times \textit{4096}) + (\textit{0x3} \times \textit{8}) = \textit{0x24018}$.

\begin{lstlisting}[
    style=CStyle,
    caption={page table allocation and encoding in \arch{}.},
    label={lst:alloc_combined},
    numberstyle=\tiny\color{codegray}\ttfamily,
    numbersep=10pt,
    xleftmargin=2.0em,
    framexleftmargin=2.0em,
    basicstyle=\ttfamily\scriptsize
]
#define MAX_ORDER 9  // up to 2MB
#define PT_OB_SHIFT 55
#define PT_OB_BITS  4
#define PT_OB_MASK  (((1ULL << PT_OB_BITS) - 1) << PT_OB_SHIFT)

// Step 1: Alloc. largest avail. contiguous region
static void *alloc_pagetable_region(void)
{
    int order = -1;
    for (int o = MAX_ORDER; o >= 0; o--) {
        if (zone_has_free_block(o))
            { order = o; break; }
    }
    if (order < 0) order = 0;
    void *base = alloc_pages(order);
    if (!base) return NULL;
    current->mm->last_pt_order = order;
    return base;
}

// Step 2: Encode OB in the appropriate entry
static inline void set_ob_entry(void *entry,
                                phys_addr_t base,
                                unsigned int order,
                                bool parent_design,
                                unsigned int ind)
{
    // For parent placement, verify index alignment
    if (parent_design) {
        while (ind % (1 << order) != 0 && order > 0)
            order--;  // fall back to smaller order
    }
    uint64_t masked_base = (base & PAGE_MASK);
    uint64_t shift_order = order << PT_OB_SHIFT;
    uint64_t val = masked_base | shift_order;
    *(uint64_t *)entry = val;
}
\end{lstlisting}

\subsection{\arch{} Page Table Allocation in the OS}

\arch{} extends the OS with a dynamic page table allocation policy.
Depending on
the placement scheme, the OS allocates contiguous page table regions and encodes the corresponding contiguity order (\emph{OB}) in different levels of the hierarchy, shown in Listing~\ref{lst:alloc_combined}.

In Step~\circled{1}, the allocator scans the buddy allocator for the largest contiguous free block available in the current NUMA zone.
It starts from the highest order (\texttt{MAX\_ORDER}) and descends until it finds a valid region.
When memory is non-fragmented, the allocation can reach 2MB, covering 512 contiguous page table pages.
If large blocks are unavailable, the allocator falls back to smaller regions.

In Step~\circled{2}, the OS records the allocation’s contiguity order (\emph{OB}) in the appropriate page table entry.
The \texttt{set\_ob\_entry()} function takes a base address, the selected order, and the  placement mode.

For the \emph{grandparent placement}, \emph{OB}  is stored one level above the allocated region, i.e., in the entry that points to the parent table.
Since all child tables under a given parent share the same contiguity size, the allocator only checks for the largest available order within that scope and mirrors the same base address and OB value across all relevant parent entries.

When an allocation with this placement fails (no available regions of a given size), the system updates the Order Bits (OBs) in the grandparent page table entry corresponding to the affected page table allocation to reflect a smaller contiguity order. This reduces the coverage of that entry while preserving correct address translation. Also, associated base pointers in the parent page table are updated consistently, and the Page Walk Cache is flushed to prevent stale metadata. The fallback simply adjusts contiguity metadata and does not require remapping, copying, or rewriting page table contents. Fallback events are infrequent because smaller contiguous regions are typically available, and across our experiments their overhead accounts for less than 1\% of total runtime.

For the \emph{parent placement}, each entry  describes a region of variable contiguity.
Before encoding the OB bits, the allocator ensures that the selected order aligns  with the table index, as shown in Lines~28--30 of Listing~\ref{lst:alloc_combined}, enforcing the constraint:
\[
I_{\text{start}} \bmod 2^{OB} = 0.
\]
If this constraint fails,
 when the allocation crosses a parent-table boundary,
the allocator retries with a smaller order that satisfies the alignment condition.
Once validated, the OB bits and base address are encoded  in the parent entry, e.g., in \textit{$pmd_i$}, allowing each parent to flexibly map a contiguous region while preserving compatibility with the radix-style software walk.

\noindent
\textbf{Implementation.}
We implement \arch{} in Linux v6.12 kernel with $\approx$600 lines of code.
We extend low-level allocators in the memory-management subsystem: \texttt{pmd/pud/p4d/pte\_alloc\_one()}
to maintain \arch{}’s contiguity-aware metadata and to guide page table placement.
We also introduce minor cleanups to the surrounding page table creation logic (e.g., in \texttt{mm/page\_alloc.c} and \texttt{mm/memory.c}) to ensure the allocator consistently respects our
policy.
All modifications are self-contained within \texttt{mm/} and require no changes to user-space APIs or applications.

\color{black}
\vspace{2pt}
\noindent \textbf{Region Lifecycle.}
\arch{} allocates page table regions on demand, using the largest contiguous block available when the first page table in a region is needed. With parent placement (the default), it reserves no memory in advance, and regions are never grown or migrated. If no large block is available, the allocator falls back to a smaller order, down to a 4KB table. Grandparent placement is less flexible: a single OB in the grandparent entry fixes one region size for all children of a parent. Without reservation, a parent whose uniform region cannot be formed falls back to 4KB tables, so 2MB allocation success drops to 42\% at 70\% fragmentation (versus 80\% for parent placement). With reservation, the OS must set aside page table pages for all children of a parent up front, which lowers region utilization to 48\% (versus 81\%). In both variants, \arch{} never triggers compaction, and regions are freed like regular page tables. We evaluate allocation latency (\S~\ref{sec-sens}, Fig.~\ref{fig:alloc_time_vs_fragm}), fallback frequency (\S~\ref{sec-dist-pte-size}, Fig.~\ref{fig:frag-dist}), and region utilization (\S~\ref{sec-encoding}, Fig.~\ref{fig:utilhist}).
\color{black}

\section{Methodology}

\noindent \textbf{Modeled Architectures.}
We use full-system, cycle-level simulations
and model
a server
with 8 cores and 64 GB of main memory.
We compare our design \emph{\system{}} to conventional four-level \emph{Radix} page tables and state-of-the-art hash-based Elastic Cuckoo Page Tables (\emph{ECPT})~\cite{ecpt}.
We also evaluate recently proposed advanced baselines:
Learned Virtual Memory (\emph{LVM})~\cite{LVM},
coalesced MMU caches~\cite{Bhattacharjee:2013:LMM} (\emph{Coalescing}),
ASAP~\cite{asap}, FPT~\cite{10.1145/3503222.3507718},
and Midgard~\cite{midgard}.
For each system, we model standard 4KB data pages, and we also evaluate environments with transparent 2MB huge pages (\emph{THP}).

Table \ref{table:architecture} shows the architectural parameters of our simulated system. Core is an out-of-order four-issue processor with private L1 and L2, and shared L3 caches.
Every core includes L1 and L2 TLBs with hardware page walkers. For all configurations that rely on radix page tables, we model page walk caches (PWCs), while \emph{ECPT} includes Cuckoo walk tables and Cuckoo walk caches.
The PWCs in both Radix and Accordion are modeled as
split page table caches (SPTC) and each page table level
(PGD/PUD/PMD) has a dedicated PWC~\cite{Barr2010TranslationCS}.
In Accordion, each entry may cover a larger contiguous page table
region (via OB metadata), increasing effective coverage and following the page walk semantics described in \S~\ref{sec:design}. All ECPT parameters use their default values from the paper \cite{ecpt}.

\begin{table}[t]
\vspace{0mm}
\caption{Architectural parameters used in the evaluation.
}
\scriptsize
\centering
\begin{tabular}{|l|l|}
\hline
\multicolumn{2}{|c|}{Processor Parameters}\\
\hline\hline
Multicore chip  &  8 4-issue OoO cores, 128-entry ROB, 2GHz\\
L1 cache  &  32KB, 8-way, 2 cyc. round trip (RT), 64B line\\
L2 cache  &  512KB, 8-way, 16 cycles RT \\
L3 cache &  Slice: 2MB, 16-way, 56 cycles RT \\
\hline\hline
\multicolumn{2}{|c|}{Per-Core MMU Parameters}\\
\hline\hline
L1 DTLB (4KB pages)  &  64 entries, 4-way, 2 cycles RT\\
L1 DTLB (2MB pages)  &  32 entries, 4-way, 2 cycles RT \\
L1 DTLB (1GB pages)   &  4 entries, 2 cycles RT \\
L2 DTLB (4KB pages)  &  1024 entries, 12-way, 12 cycles RT \\
L2 DTLB (2MB pages)  &  1024 entries, 12-way, 12 cycles RT \\
L2 DTLB (1GB pages)  &  16 entries, 4-way, 12 cycles RT \\
Page Walk Cache (PWC)  & 3 levels, 32 entries/level, FA, 4 cycles RT \\
\hline\hline
\multicolumn{2}{|c|}{Main-Memory Parameters}    \\
\hline\hline
Capacity; \#Channels; \#Banks & 64GB; 2; 8 \\
$t_{RP}$-$t_{CAS}$-$t_{RCD}$-$t_{RAS}$ & 11-11-11-28 \\
Frequency; Data rate & DDR5-4800 \\
\hline
\end{tabular}
\label{table:architecture}
\end{table}

\noindent \textbf{Modeling Infrastructure.}
We use full-system simulation with QEMU~\cite{bellard2005qemu}, SST~\cite{sst}, and DRAMSim3~\cite{li2020dramsim3}. We also  implement our proposed OS-level modifications in Linux 6.12 to quantify the runtime and software overheads of our design on real hardware.
\color{black}We experiment with different fragmentation levels using an open-source
fragmentation tool~\cite{fragtool} that runs inside the simulated Linux
system. For a target block size, the tool allocates all free memory and
then releases every page except one 4KB page per aligned block of that
size, so that the buddy allocator cannot form free blocks of the target
size while smaller blocks remain available. For example, a 1GB target
leaves no free 1GB block. By varying the target size and the
fraction of memory it is applied to, we construct a range of
fragmentation states, from the production state of
Figure~\ref{fig:profiling-fragmentation} to more severe states that
eliminate contiguity at smaller granularities. All configurations start
from the same post-fragmentation checkpoint, so every design is
evaluated under identical and reproducible memory conditions. For each
state, we report the fraction of free memory in blocks of each size, the
metric of Figure~\ref{fig:profiling-fragmentation}, as measured by Linux
through \texttt{/proc/buddyinfo}.
\color{black}

\noindent \textbf{Workloads.}
We evaluate a diverse set of workloads with varying degrees of TLB pressure, in the domains of graph analytics, bioinformatics, high-performance computing (HPC), key-value stores, and systems.
Specifically, we use six graph applications from the GraphBIG benchmark suite \cite{graphbig}: Degree Centrality (DC), which performs social graph analysis; Breadth-First Search (BFS) and Depth-First Search (DFS), which represent graph traversal algorithms; and three graph analytics kernels, Single Source Shortest Path (SSSP), Connected Components (CC), and PageRank (PR),for topological analysis, graph flow, and web relevance computations.

We also use MUMmer from the BioBench suite \cite{biobench}, which performs genome-scale sequence alignment. From the HPC domain, we use GUPS from the HPC Challenge benchmark \cite{hpcc_benchmarks}, a random-access workload that measures integer memory update throughput.
For key-value store, we use Memcached~\cite{memcached}, a distributed memory caching system.
Finally, we use XSBench \cite{Tramm:wy} which models a core compute kernel of the Monte Carlo neutron transport algorithm.

\color{black}
We generate graphs with 1M nodes whose edges follow the Twitter dataset distribution.
For Memcached we use workload B (95\% read / 5\% write, Zipfian request distribution).
\color{black}
Memory footprints are
9.3 GB for the graphs, 6.9 GB for MUMmer,
32 GB for GUPS, 24 GB for Memcached, and 5.6 GB for XSBench. For each workload, we conduct full-system simulations across all configurations.
We execute detailed simulations on
the region of interest (ROI)
in each workload.
We warm up the system for
50 million instructions per core, and then measure for 500 million instructions per core.

\section{Evaluation}
\label{sec:eval}

\subsection{Application Speedup}
\begin{figure}[h]
    \centering
    \includegraphics[width=\linewidth]{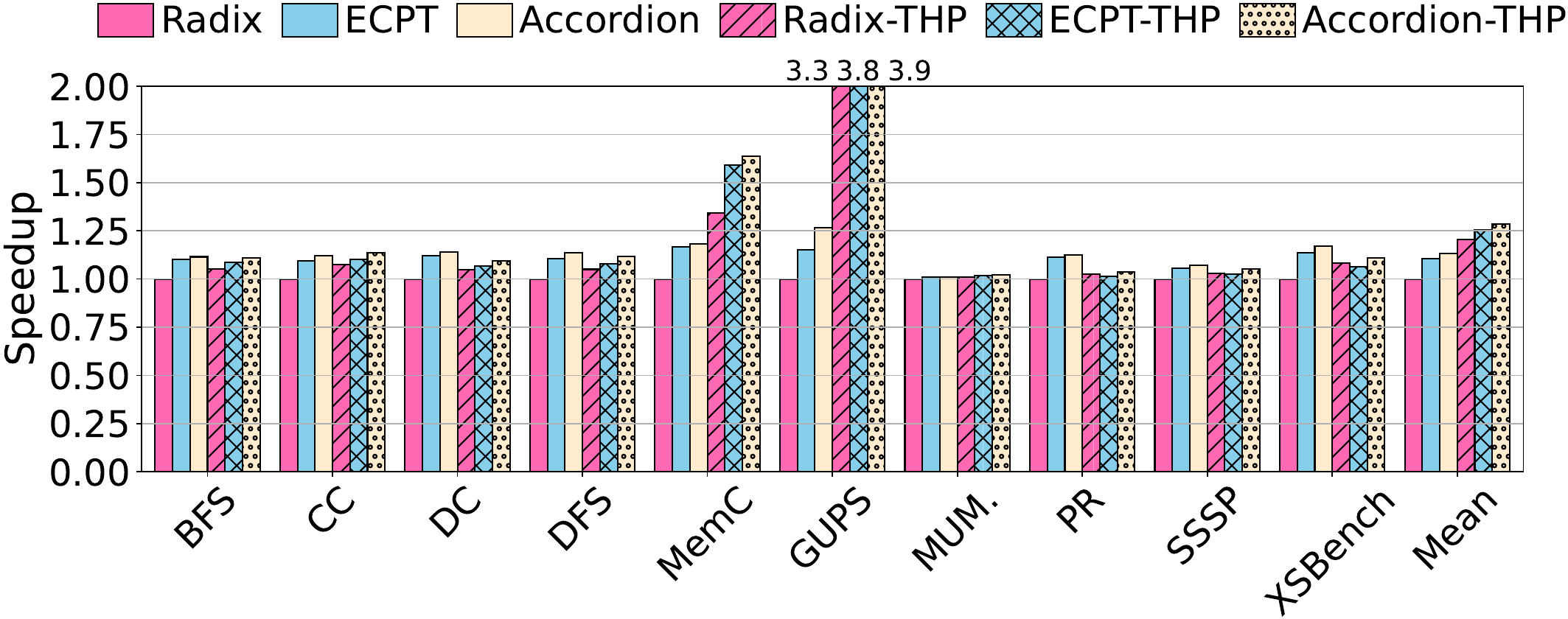}
    \caption{Normalized performance across workloads of \emph{Radix}, \emph{ECPT} and \emph{\system{}}, with and without THP.}
    \label{fig:performance_combined}
\end{figure}

Figure~\ref{fig:performance_combined} shows the speedup of
\emph{ECPT} and
\emph{\system{}} over \emph{Radix} for setups with and without THP.
All speedups are relative to \emph{Radix} without THP.
Here, the level of fragmentation is set to 0\%.
Later, we will see the results under different levels of fragmentation.
We first focus on a setup without THP.

\emph{\system{}}
outperforms \emph{Radix} across all applications.
By allocating page tables in larger contiguous regions,
\emph{\system{}} reduces pressure on PWCs, enabling higher hit rates and shortening page table walks.
The gains are highest for applications with a large memory footprint (e.g., GUPS) and for those with irregular access patterns (e.g., XSBench).
On average across all applications,
\emph{\system{}} has a speedup of
1.13$\times$
over \emph{Radix}.

By trading sequential memory accesses for parallel ones on a page walk, \emph{ECPT} outperforms \emph{Radix}.
However, this design requires significant re-architecting of page table implementation and management, both in hardware and in software.
Additionally, due to the inherently high memory parallelism during page walks, \emph{ECPT} also creates more memory traffic due to page walks and consume a large amount of memory bandwidth, which may become a performance bottleneck as we will demonstrate in the next section.
\emph{\system{}} achieves an average speedup of
1.03$\times$ over \emph{ECPT} while maintaining the memory space-efficient and memory bandwidth-efficient aspects of a radix page table structure.

Figure~\ref{fig:performance_combined}
also shows the speedup of the THP-enabled architectures over \emph{Radix} (4KB data pages only).
We observe substantial performance improvements compared to the 4KB-only baseline.
With THPs,
all architectures reduce the number of TLB misses on large contiguous 2MB data pages.
Compared to \emph{Radix},
\emph{Radix-THP} achieves up to $3.3\times$ speedup, while
\emph{\system{}-THP} delivers even higher gains of up to $3.5\times$.
\color{black} \emph{\system{}-THP} consistently outperforms \emph{Radix-THP}, achieving an average speedup of 1.07$\times$ over \emph{Radix-THP}. On the other hand, \emph{ECPT-THP} outperforms \emph{Radix-THP}, with an average speedup of $1.042\times$. Thus, \emph{\system{}-THP} outperforms \emph{ECPT-THP} by an average of $1.025\times$.
\color{black} The benefits of THP-based data mappings and contiguity-aware page tables in \arch{} are complementary:
THPs reduce page walk frequency, while \emph{\system{}} accelerates walks by shortening the translation path.

\subsection{Understanding Accordion Benefits}

\begin{figure}[h]
\vspace{0mm}
    \centering
    \includegraphics[width=\linewidth]{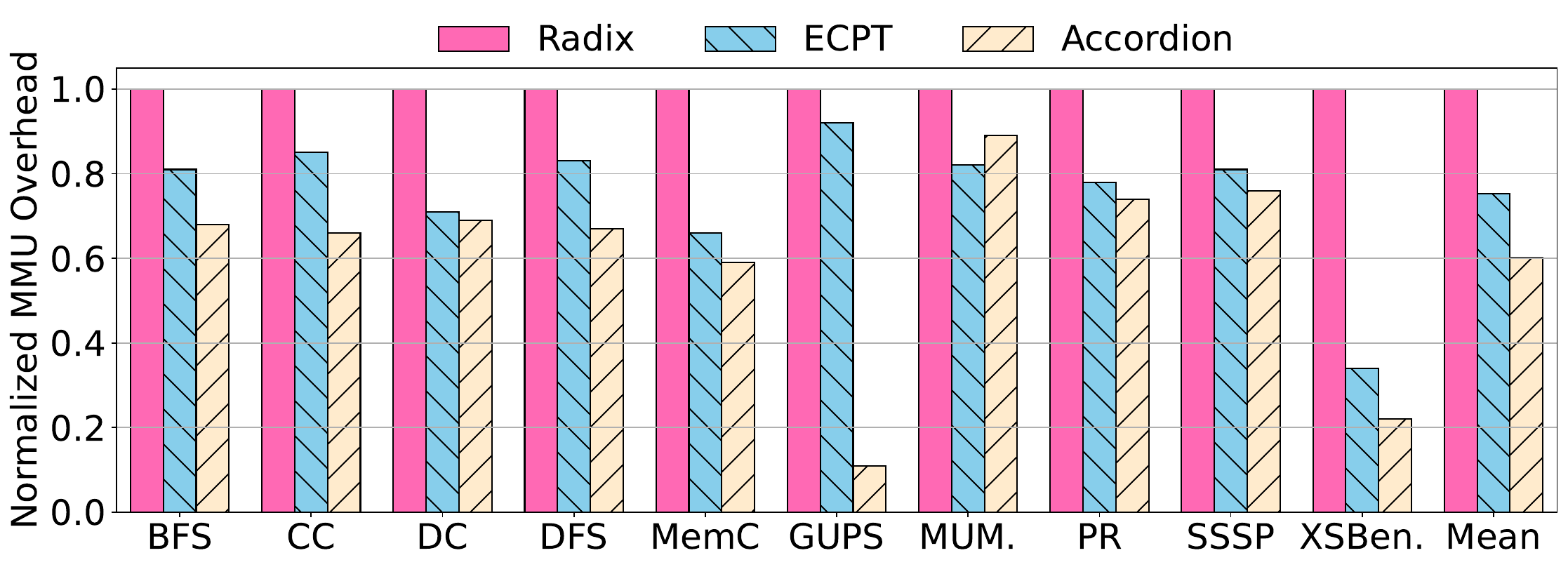}
    \caption{\color{black}Average time in page walks, normalized to Radix.\color{black}}
    \label{fig:mmu_time}
\end{figure}

\vspace{1pt}
\noindent \textbf{MMU Overhead.}
Figure~\ref{fig:mmu_time} shows the normalized time spent on page walks.
Compared to \emph{Radix}, \system{} reduces page walk time by 41\% on average with 4KB data pages.
The improvement is particularly pronounced for workloads with irregular memory access patterns or high TLB pressure.
With THP, \system{} still reduces translation overheads by 34\%.

\begin{figure}[h]
    \centering
    \includegraphics[width=\linewidth]{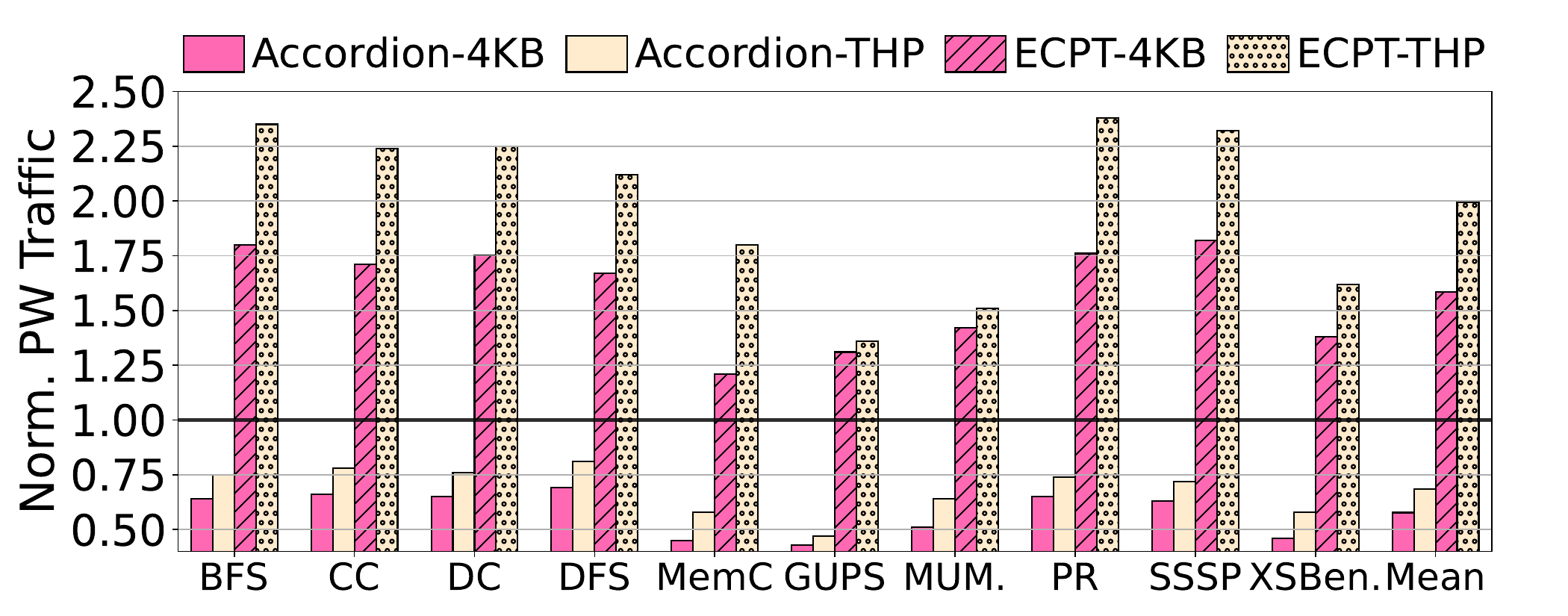}
    \caption{Normalized page walk traffic.}
    \label{fig:pw_traffic}
\end{figure}

\vspace{1pt}
\noindent \textbf{Page Walk Traffic.}
Figure~\ref{fig:pw_traffic} shows the page walk traffic, normalized to the corresponding Radix configuration (4KB and THP, respectively).
Compared to Radix, \system{}  reduces the page walk memory traffic by 42.3\% because it increases the effective coverage of each PWC entry.
Compared to ECPT, \system{} reduces page walk traffic by more than $1.5\times$ on average.
In ECPT, a page walk sends multiple parallel fetches to all tables for different ways and page sizes, leading to the increased bandwidth usage by page walks.

\begin{figure}[h]
    \centering
    \includegraphics[width=\linewidth]{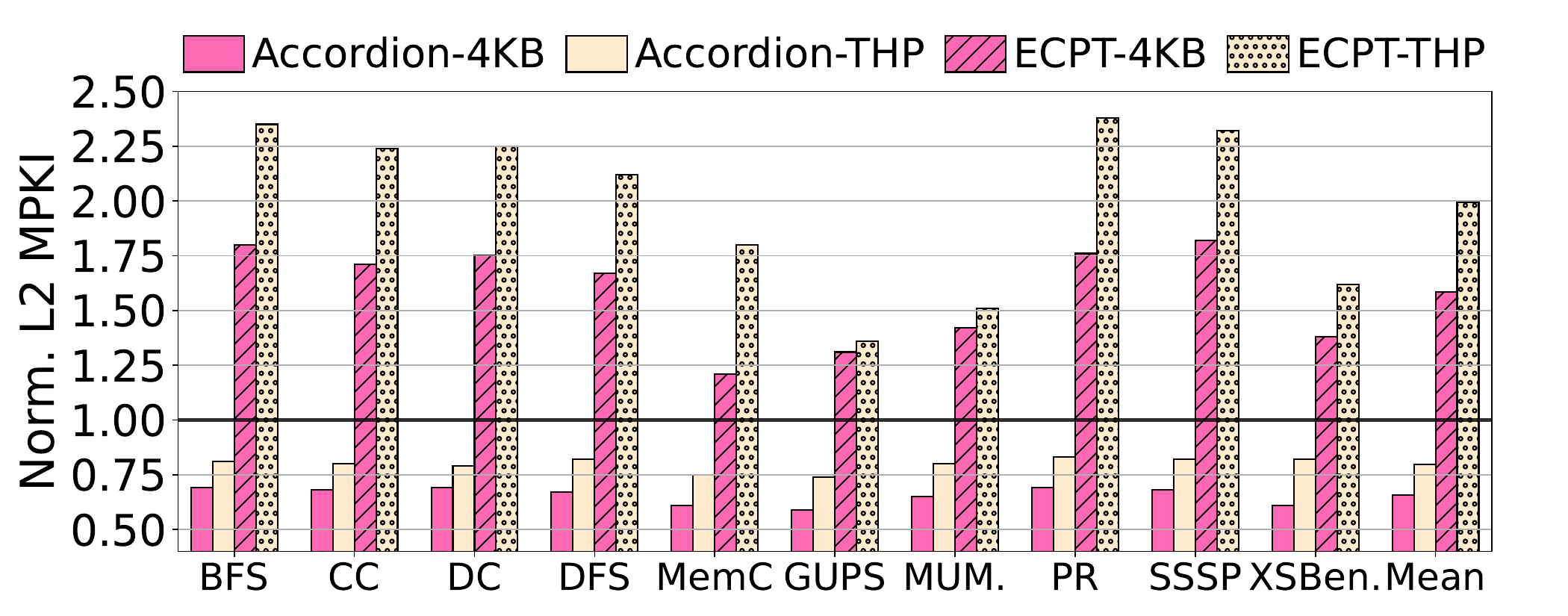}
    \caption{Normalized L2 cache MPKI.}
    \label{fig:l2_mpki}
\end{figure}

\vspace{1pt}
\noindent \textbf{L2 Cache Misses per Kilo-Instructions (MPKI).}
Figure~\ref{fig:l2_mpki} shows the L2 cache MPKI normalized to the corresponding Radix configuration.
By reducing the number of memory accesses during page walks, \system{}  lowers the pressure on the L2 cache, achieving 34.4\% lower L2 cache MPKI on average compared to Radix and 58.6\% lower vs. ECPT.
In contrast, ECPT incurs higher cache pressure due to multiple parallel accesses required to probe different cuckoo table locations during translation, bringing more page table entries to the caches and causing contention with application data.

\begin{figure}[h]
    \centering
    \includegraphics[width=1\linewidth]{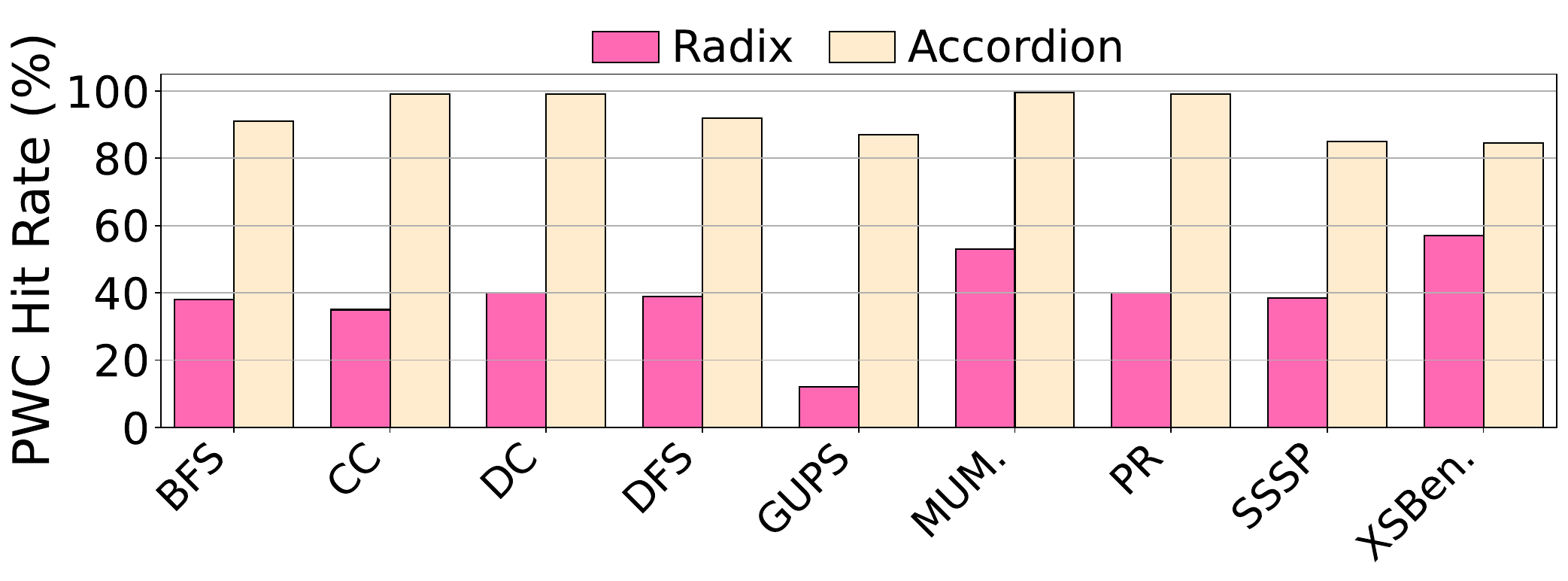}
    \caption{PWC hit rate for Radix and Accordion.}
    \label{fig:pwc_hit}
\end{figure}

\vspace{1pt}
\noindent \textbf{PWC Hit Rate.}
Figure~\ref{fig:pwc_hit} shows PWC hit rate.
\system{} improves PWC effectiveness by enabling each entry to cover larger contiguous regions of page tables.
Radix achieves an average PWC hit rate of 44\%, while Accordion increases this to 95\% (12.6$\times$ reduction in MPKI).
For some workloads (e.g., BFS, DFS), the hit rate increases from around 45\% to as high as 99\%.
This higher hit rate directly reduces page walk latency and memory traffic, explaining the improvements observed in MMU overhead and overall performance.

\subsection{Sensitivity Studies}
\label{sec-sens}

\begin{figure}[h]
    \centering
    \includegraphics[width=\linewidth]{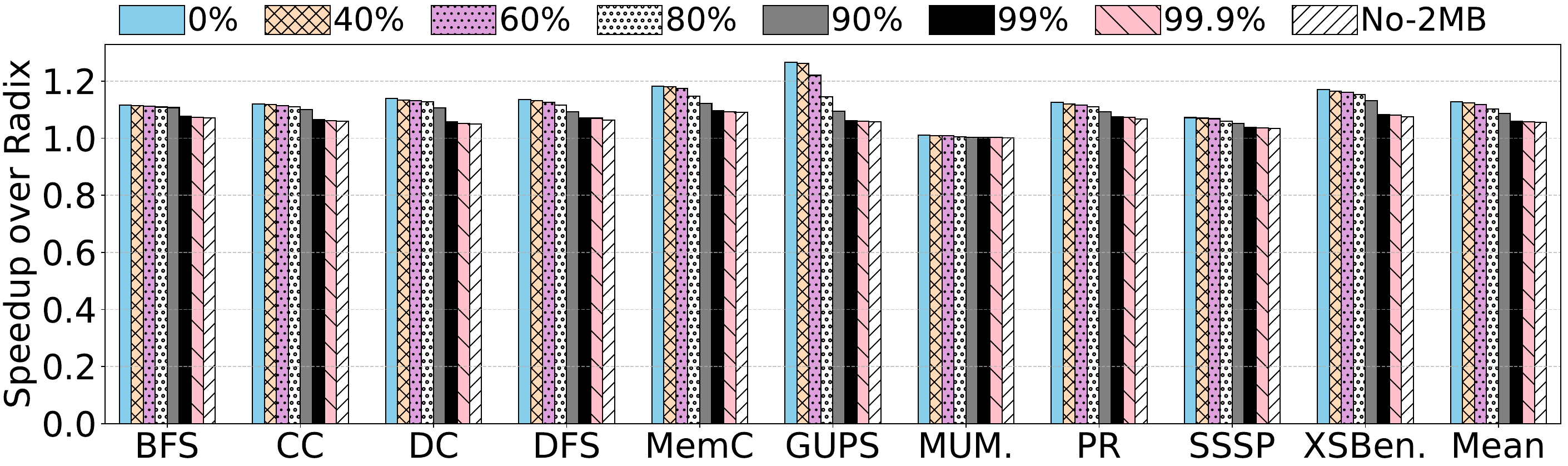}
    \caption{Speedup of \system{} page tables over Radix page tables with different levels of memory fragmentation.}
    \label{fig:frag-perf}
\end{figure}

\vspace{1pt}
\noindent \textbf{Sensitivity to Memory Fragmentation.}
\color{black}
We define fragmentation level with respect to 2MB contiguity as
$1 - F_{\geq 2\text{MB}}/F$, where $F$ is the total free memory and
$F_{\geq 2\text{MB}}$ is the free memory in blocks of 2MB or larger, both measured
from the buddy-allocator free lists. 0\% means that all free memory can serve
2MB allocations, and the ``no 2MB'' means that no free block of 2MB or larger
exists. The fragmentation tool~\cite{fragtool} fragments memory to a target level, and
we sweep 0\%--90\% in 10\% steps, 99\%, 99.9\%, and ``no 2MB''.
\color{black}
Figure~\ref{fig:frag-perf}
shows the speedup of \emph{\system{}} over \emph{Radix}
under varying levels of physical memory fragmentation, from 0\% to 99.9\%.
We also include a setup with no available 2MB regions.
\emph{\system{}} maintains
stable performance across fragmentation scenarios even up to 40\% fragmentation.
Across most workloads, performance fluctuates within a narrow band of approximately 0.5\%--1.5\%.
At higher fragmentation, \emph{\system{} still provides gains}.
\color{black}
The high fragmentation levels reflect the production servers in Section~\ref{sec:back}. The median Meta server (Figure~\ref{fig:profiling-fragmentation}) falls in the 80--90\% range, and the ``no 2MB'' setup reflects the servers that lack any 2MB contiguity~\cite{contiguitas}. At 90\% fragmentation,
which is representative of heavily loaded, long-running datacenter environments,
the average speedup is still 1.1$\times$ over \emph{Radix}.
\color{black}

\begin{figure}[h]
    \centering
    \includegraphics[width=1\linewidth]{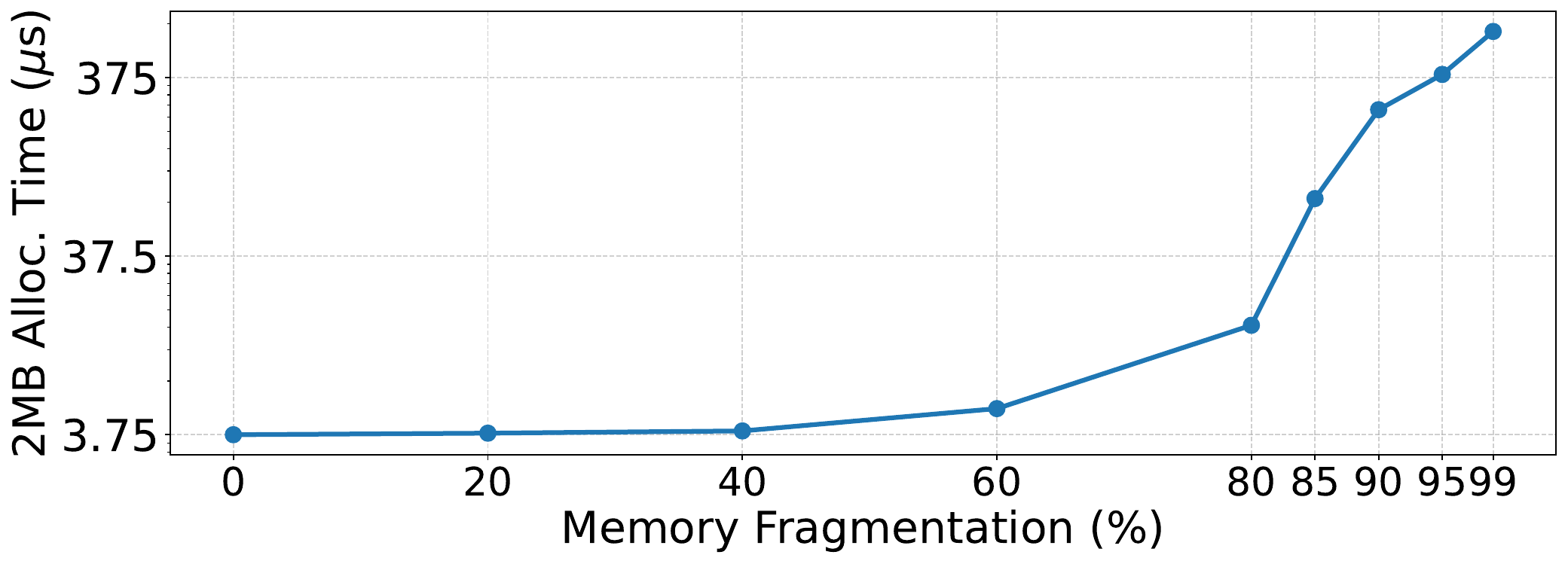}
    \caption{\color{black}Allocation time for a contiguous 2MB memory region under varying levels of fragmentation.\color{black}}
    \label{fig:alloc_time_vs_fragm}
\end{figure}

\emph{GUPS} shows the highest sensitivity to fragmentation, decreasing from 1.265$\times$ at 0--20\% fragmentation to 1.145$\times$ at 80\%.
Other workloads, such as \emph{XSBench}, show a mild and smooth decline, while graph workloads and \emph{MUMmer} experience negligible slowdowns.
Although it is theoretically possible to recover 2MB contiguous regions through memory compaction, it becomes increasingly expensive as memory fragmentation increases. As shown in Figure~\ref{fig:alloc_time_vs_fragm}, the allocation time for a 2MB region grows by nearly two orders of magnitude from low to highly fragmented memory. \system{} efficiently exploits smaller available contiguous regions are already available, rather than doing expensive defragmentation.

\color{black}

\begin{figure}[h]
\vspace{0mm}
    \centering
    \includegraphics[width=1\linewidth]{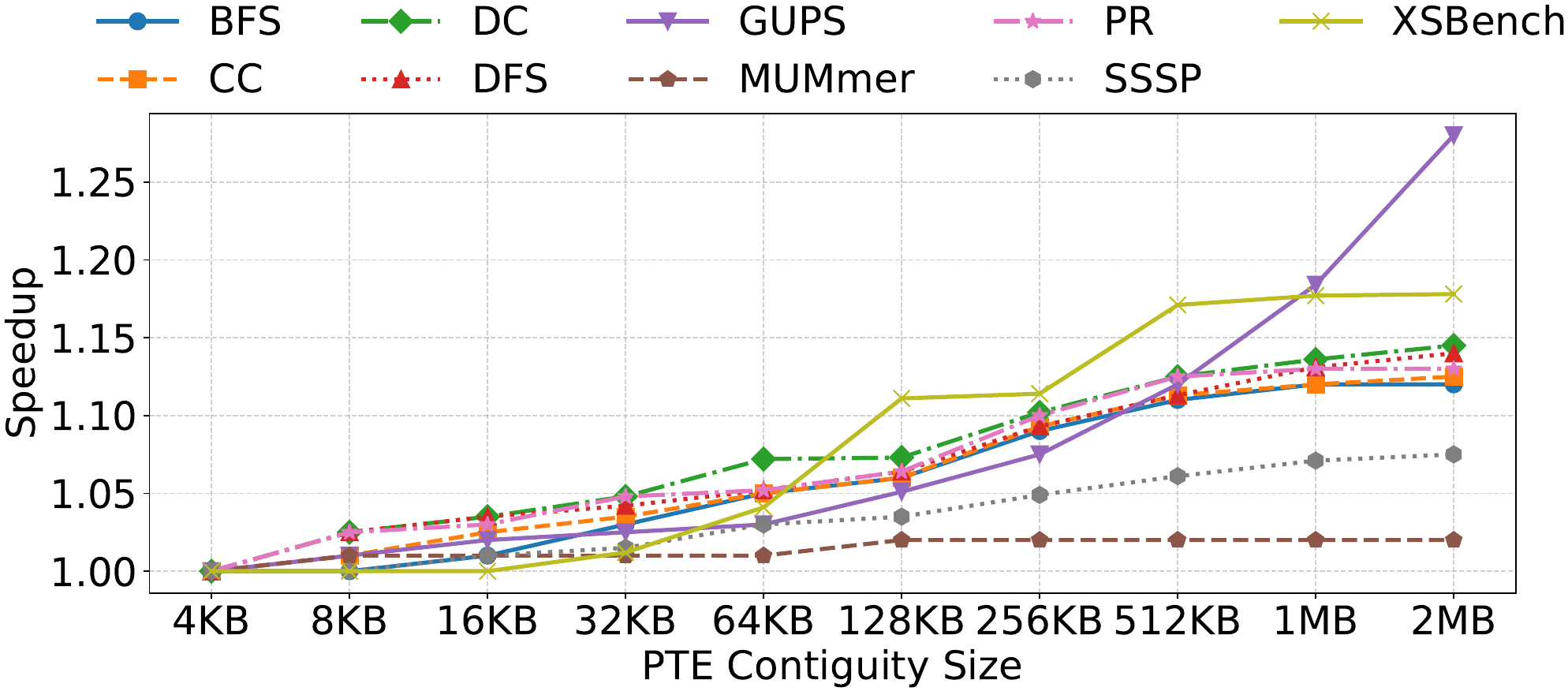}
    \caption{\color{black} \system{} sensitivity to max available contiguity.}
    \label{fig:contiguity-sensitivity}
\end{figure}

\color{black}
\vspace{1pt}
\noindent \textbf{Sensitivity to Maximum Available Contiguity.}
Figure~\ref{fig:contiguity-sensitivity} analyzes performance scaling with different levels of contiguity in PTE-level page tables, from 4KB to 2MB. In this way, we analyze \system{}'s performance with different maximum available contiguity.
All workloads benefit from increased contiguity, but the magnitude of improvement varies depending on access locality and TLB pressure.
GUPS exhibits the largest gain of 1.28$\times$ when PTEs are grouped in 2MB regions,
DC and DFS improve by 14-15\%.
\color{black}

\color{black}

Workloads with smaller footprints or limited translation activity (MUMmer and SSSP) see marginal benefits ($\approx$1--3\%).
The majority of workloads exhibit near-linear improvement up to 512KB, after which gains stay flat, indicating diminishing returns once the PWC captures most of the contiguous region.
Hence, even modest contiguity (100s of KBs) yields substantial benefits, while full 2MB coalescing provides additional but incremental improvements for translation-heavy workloads.

\color{black}
The 32KB point in Figure~\ref{fig:contiguity-sensitivity} is the upper bound of
\emph{Coalescing}~\cite{Bhattacharjee:2013:LMM}. Coalescing merges PWC
entries only within one 64B cache line, i.e., eight PMD entries that point to eight
4KB PTE tables, so it can exploit at most 32KB of page table contiguity.
\system{} improves on this bound as soon as regions grow beyond 32KB, without
requiring 2MB contiguity. With 64KB regions, the average speedup already rises from
1.03$\times$ to 1.04$\times$, and with 128KB and 256KB regions it
reaches 1.06$\times$ and 1.08$\times$, about two to three times the
gain available to Coalescing. Contiguity beyond 32KB is common in production: on the median server in
Figure~\ref{fig:profiling-fragmentation}, 44\% of the free memory is in blocks of
64KB or larger and 35\% in blocks of 128KB or larger. Coalescing cannot exploit
this contiguity, whereas \system{} can.

\color{black}
\color{black}
\begin{figure}[h]
    \centering
    \includegraphics[width=1\linewidth]{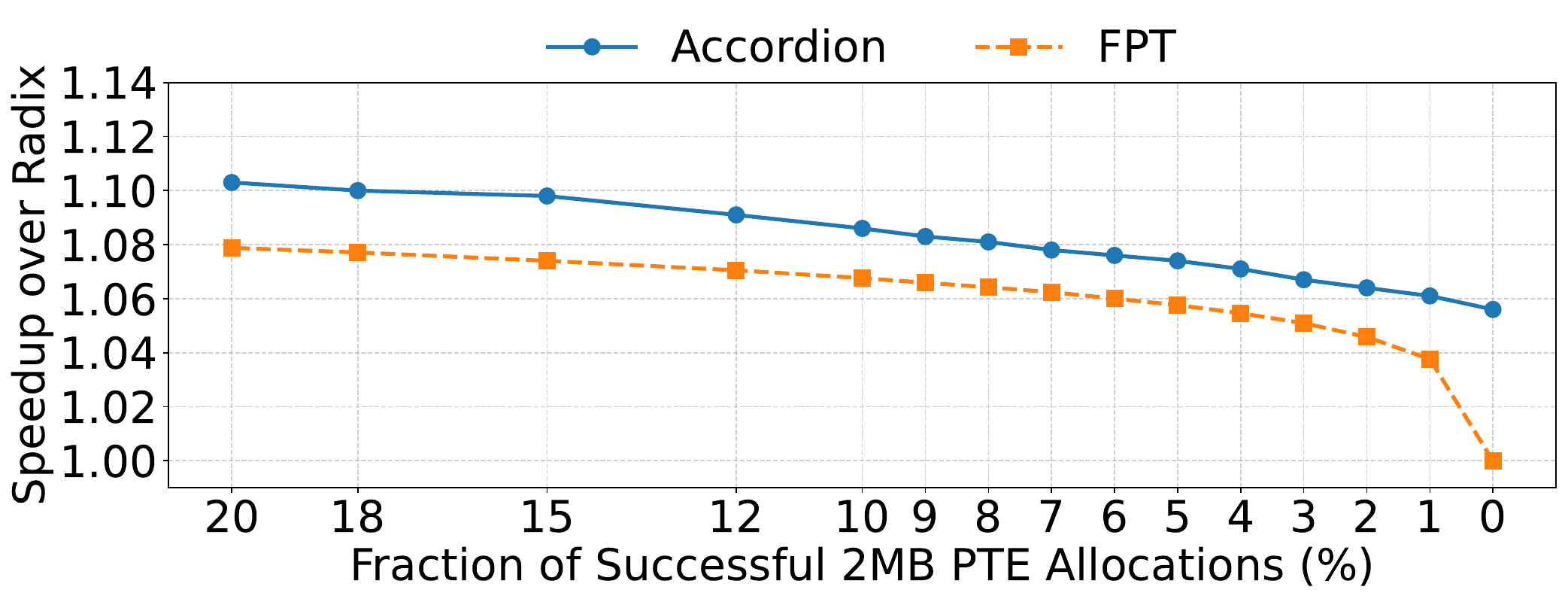}
    \caption{\color{black}Impact of the availability of 2MB contiguous page table regions on Accordion and FPT performance.\color{black}}
    \label{fig:fpt-ac-frag}
\end{figure}

\color{black}
Figure~\ref{fig:fpt-ac-frag} compares
Accordion-4KB \color{black} and FPT-4KB under increasingly fragmented memory   by varying the fraction of successful 2MB PTE allocations. As the availability of 2MB contiguous regions decreases, the performance of FPT degrades rapidly, eventually approaching the Radix baseline when no such regions remain. In contrast, Accordion maintains high performance even under severe fragmentation by transparently exploiting smaller contiguous page table regions. This highlights a key advantage of Accordion: rather than depending on the availability of 2MB contiguous allocations, it can adapt to the amount of contiguity present in the system and continue to provide substantial translation benefits.

\begin{figure}[h]
    \centering
    \includegraphics[width=1\linewidth]{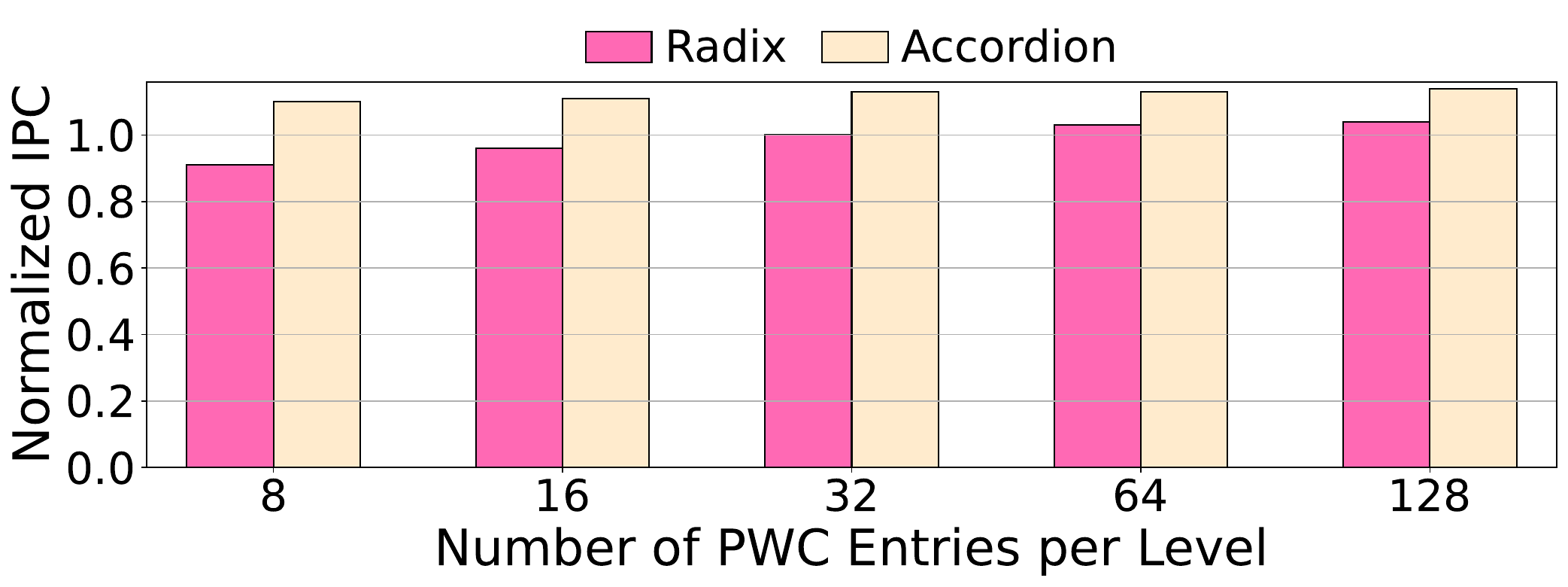}
    \caption{\color{black}IPC with different numbers of PWC entries per level, normalized to \emph{Radix} with 32 entries.\color{black}}
    \label{fig:pwc_size}
\end{figure}

\color{black}
\vspace{1pt}
\noindent \textbf{Sensitivity to PWC Size.}
Figure~\ref{fig:pwc_size} varies the number of PWC entries per level from 8 to 128 (32 by default) at unchanged access latency. This setup favors \emph{Radix}: \system{}'s area overhead (0.3\%, Section~\ref{sec:area-power}) would buy less than one extra entry per level, and \system{} pays 2 extra cycles that larger \emph{Radix} PWCs do not. Even so, a 4$\times$ larger PWC improves \emph{Radix} by only 4\%, while \system{} with the default size improves \emph{Radix} by 13\%. \system{} with only 8 entries still outperforms \emph{Radix} with 128 entries by 5.7\%. Since each \system{} entry covers up to 512$\times$ more page table space, adding PWC entries cannot match its reach.

\color{black}
\vspace{1pt}
\noindent \textbf{Sensitivity to TLB Capacity.}
We also evaluate a larger TLB to better understand the effectiveness of Accordion.
We increase TLB capacity by 4$\times$ from 2K to 8K entries, while keeping the access latency unchanged.
In Radix, increasing the L2 TLB size improves performance by 4.7\%.
Accordion with 2K and 8K entries improves performance over Radix with the same TLB size by 13\% and 11\%, respectively.
Notably, Accordion with 2K entries still outperforms Radix with 8K TLB entries by 8\%: Accordion improves translation efficiency beyond what can be achieved by scaling TLB capacity.

\begin{figure}[h]
    \centering
    \includegraphics[width=\linewidth]{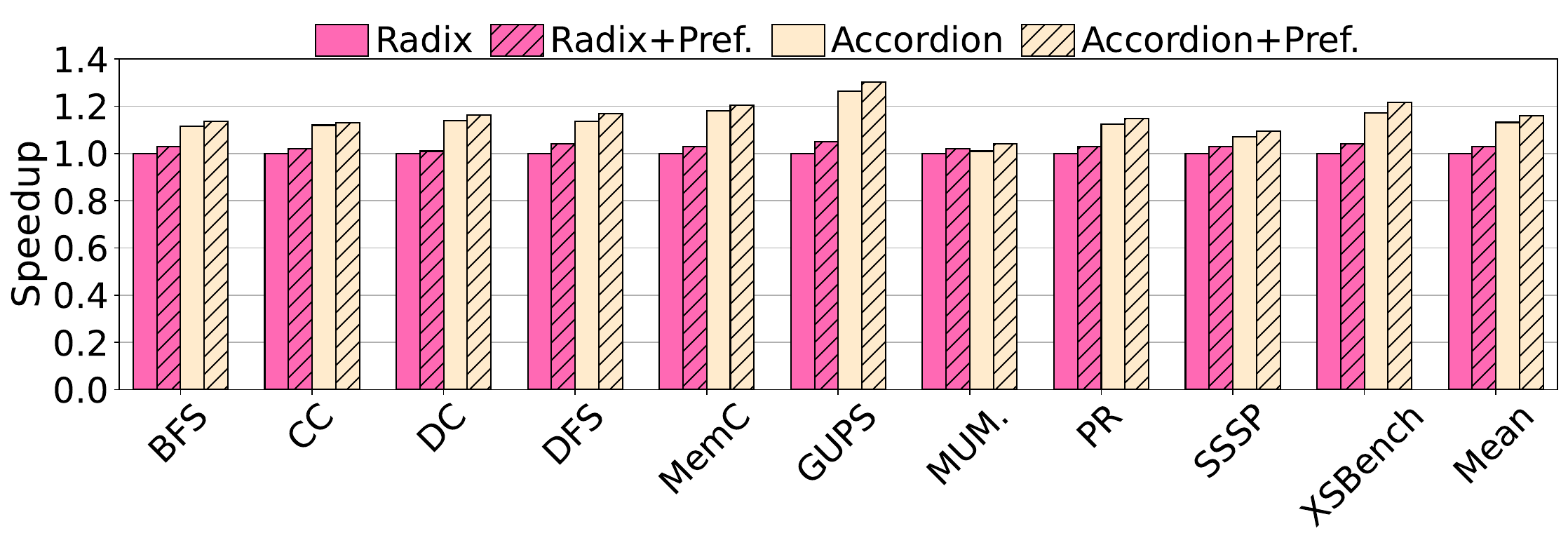}
    \caption{\color{black} Speedup of \emph{Radix} and \emph{\system{}} without and with data prefetching (BertiGO~\cite{bertigo}), normalized to base \emph{Radix}.}
    \label{fig:prefetch}
\end{figure}

\color{black}
\vspace{1pt}
\noindent \textbf{Interaction with Prefetchers.}
Hardware prefetchers hide memory latency and could
reduce the benefit of faster page walks. To quantify this, we use BertiGO~\cite{bertigo}, the best-performing prefetcher of the 4th Data Prefetching Championship, in both \emph{Radix} and \emph{\system{}}.
Figure~\ref{fig:prefetch} shows the results, normalized to \emph{Radix} without prefetching. On average, the prefetcher improves \emph{Radix} by 1.030$\times$ and \emph{\system{}} from 1.132$\times$ to 1.161$\times$. Hence, \emph{\system{}} improves performance over \emph{Radix} with the same prefetcher by 1.127$\times$, retaining about 96\% of its gain without prefetching. Even without prefetching, \emph{\system{}} outperforms \emph{Radix} with prefetching by 1.099$\times$. The benefits remain largest for translation-intensive workloads with irregular accesses, e.g., GUPS and XSBench.

Data prefetchers target the latency of data accesses, while \emph{\system{}} reduces the latency and memory traffic of page walks. Prefetches might also require translations, and \emph{\system{}} makes these walks faster. Irregular data prefetchers like Prodigy~\cite{prodigy} and DMP~\cite{dmp} also target indirect data accesses rather than page table accesses. Thus, \emph{\system{}} is complementary to them.

Similarly, TLB prefetchers~\cite{agiletlb,morrigan} hide translation latency by issuing page walks ahead of demand. Each prefetch still traverses the page table, so \emph{\system{}}'s higher PWC reach reduces the cost of these walks, too. We evaluate Accordion and Radix with Agile TLB Prefetcher ~\cite{agiletlb}. Radix improves its performance by 4.5\%, while \system{} improves its performance by 3.9\%. Thus, with TLB prefetching, \system{} outperforms Radix by 1.126$\times$.

\color{black}

\color{black}

\color{black}
\subsection{Distribution of PTE Allocation Sizes}
\label{sec-dist-pte-size}

\begin{figure}[h]
    \centering
    \includegraphics[width=1\linewidth]{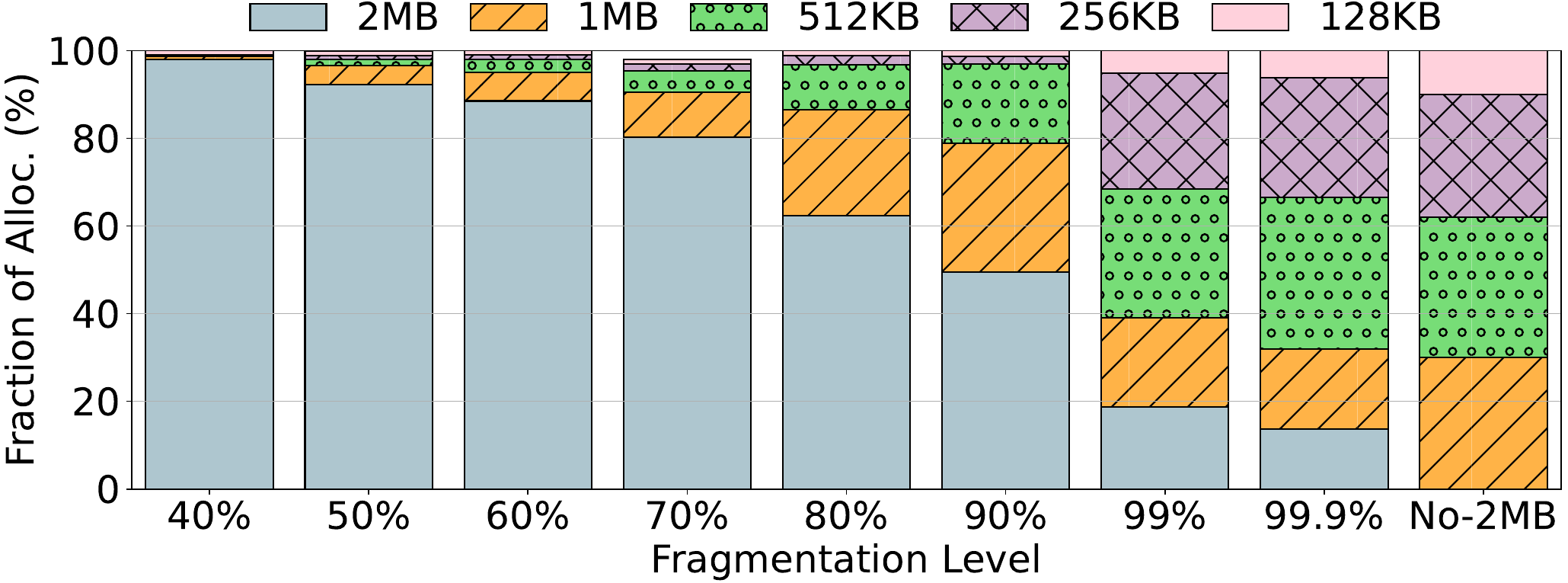}
    \caption{Distribution of PTE allocation sizes in \system{} with different memory fragmentation levels.}
    \label{fig:frag-dist}
\end{figure}

\color{black}
Figure~\ref{fig:frag-dist} shows the distribution of PTE allocation sizes, i.e., the allocation orders returned by the Linux buddy allocator for \system{}'s page table regions, under the same fragmentation levels as Figure~\ref{fig:frag-perf}.
\color{black}
With 0--40\% fragmentation, the allocator returns mostly 2MB regions, with only small amounts of smaller regions.
With 50\%--70\% fragmentation, the allocator begins to rely
on smaller regions as large contiguous regions become scarce.
The share of 2MB allocations drops from  90\% to 80\%, while 1MB and 512KB regions grow to 10\% combined.
Beyond 70\%, the shift accelerates:
at 90–99.9\%, small and mid-sized allocations dominate, with 2MB allocations accounting for less than 20\% of all  allocations.
This explains Figure~\ref{fig:frag-perf}: workloads that rely on large contiguity slow down the most as fragmentation forces smaller allocations, while the system’s ability to form 2MB tables up to 60\% fragmentation explains the mild performance drop in that range.

\subsection{Choice of Contiguity Information Encoding}
\label{sec-encoding}

\begin{figure}[h]
    \centering
    \includegraphics[width=\linewidth]{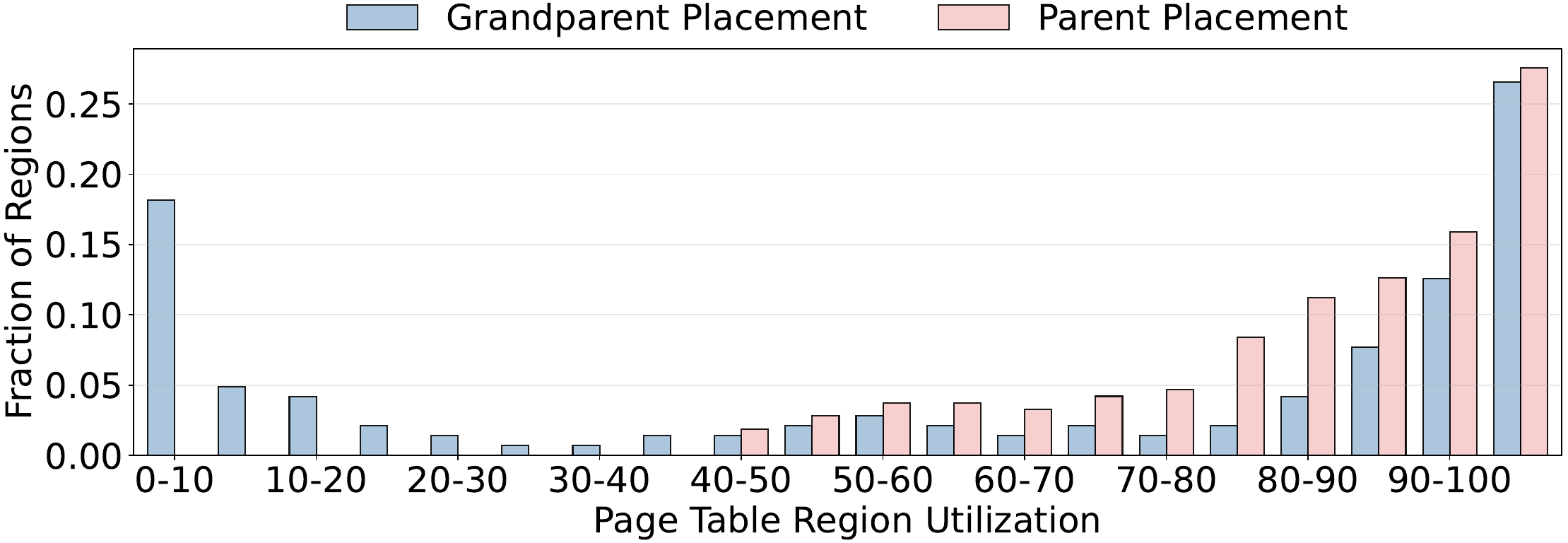}
    \caption{Utilization of contig. page table regions.}
    \label{fig:utilhist}
\end{figure}

We compare \emph{parent} and \emph{grandparent} placement.
While parent placement requires a few extra cycles in the PWC to determine the region size ($\approx$2--4 cycles),
this overhead causes application performance to degrade by less than 1\%.
In return, parent placement has greater flexibility in allocating contiguous regions, allowing different child tables to use different contiguity levels and better adapt to fragmentation.
Figure~\ref{fig:utilhist} shows the utilization of page table regions with the two design options.
\emph{Parent} placement
improves memory utilization, increasing the average region utilization from  48\% to 81\%.
Additionally, parent placement shifts most regions into higher utilization ranges (above 70\%), while grandparent placement results in a large fraction of underutilized regions.

\subsection{Comparison to Advanced Baselines}

We compare \emph{\arch{}} to:
(i) \emph{Midgard}~\cite{midgard} reduces address translation overheads using an intermediate address space
for data in the cache hierarchy, avoiding page walks for cache hits;
(ii) \emph{ASAP}~\cite{asap} exploits virtual
and physical contiguity to allocate leaf page tables in contiguous
physical memory and prefetch them during page walks;
(iii) \emph{Coalescing}~\cite{Bhattacharjee:2013:LMM}  coalesces MMU cache entries for contiguous page tables but at cache line granularity, i.e., exploiting the page table contiguity of up to only 32KB;
(iv) \emph{FPT}~\cite{10.1145/3503222.3507718}
 and
(v) \emph{LVM}~\cite{LVM} uses learned index to reduce address translation overheads.

\color{black}
All designs share the server configuration of Table~\ref{table:architecture}. Radix-based designs (FPT, ASAP, Coalescing, Accordion) use the same PWCs configurations. LVM has its LVM-PWC with 16 fully associative entries at 2 cycles as in the paper.
ASAP allocates its leaf-level page tables in contiguous physical memory and prefetches them on page walks;  fragmentation makes such large contiguous allocations unrealistic. FPT folds adjacent levels of Radix Page Tables when 2MB contiguous physical memory is available; due to fragmentation, such large allocations are difficult.
Coalescing allocates up to 8 contiguous PTEs in a single entry. Midgard uses the following configuration as in the original paper: VLB: L1(I,D): 48 entries, fully associative, 1 cycle L2 (VMA-based VLB): 16 VMA entries, 3 cycles.
\color{black}
We measure that, for 4KB-sized pages,
\emph{Midgard}, \emph{ASAP}, \emph{Coalescing}, \emph{FPT}, \emph{LVM}, and \emph{Accordion}
achieve average speedups over \emph{Radix}
of 1.006, 1.053, 1.057, 1.098, 1.137, and 1.132, respectively.
Similar performance gains are observed with THP.

\color{black}
\begin{table}[h]
\caption{\color{black}Translation statistics with 4KB pages.\color{black}}
\scriptsize
\centering
\setlength{\tabcolsep}{4pt}
\begin{tabular}{|l|c|c|c|c|}
\hline
 & PW time & PW traffic & PWC hit rate & L2 MPKI \\
\hline\hline
Radix     & 1.00 & 1.00 & 44\% & 1.00 \\
ECPT      & 0.75 & 1.62 & --   & 1.58 \\
Midgard   & --   & 0.89 & --   & 0.98 \\
ASAP      & 0.84 & 1.17 & 82\% & 1.01 \\
FPT       & 0.75 & 0.63 & 25\% & 1.01 \\
LVM       & 0.69 & 0.57 & 99\% & 0.99 \\
\hline
\textbf{\arch{}} & \textbf{0.61} & \textbf{0.58} & \textbf{95\%} & \textbf{0.66} \\
\hline
\end{tabular}
\label{tab:breakdown}
\end{table}

Table~\ref{tab:breakdown} shows sources of differences. \arch{} has the shortest page walk time and the lowest L2 MPKI.
\emph{ASAP} shortens page walks via prefetching, but it increases page walk traffic by 17\%.
\emph{FPT} reduces traffic by flattening levels when 2MB are available, but falls back to radix  otherwise.
\emph{Midgard} avoids page walks for data that hits in the cache, so frequent L3 misses limit its benefit on large-footprint workloads.
\emph{LVM} matches the low traffic of \arch{}, but requires a complete page table redesign.
\emph{ECPT} shortens walks through parallel lookups, but generates 1.62$\times$ the traffic of Radix and 58\% higher L2 MPKI.
As all designs perform the same number of page walks, memory references per walk follow page walk traffic: \arch{} reduces them from 1.92 to 1.09.
With THP, trends are the same: versus \emph{Radix-THP}, \arch{}\emph{-THP} reduces page walk time by 33\% and traffic by 32\%, raises the PWC hit rate from 59\% to 97\%, and reduces memory accesses per walk from 1.48 to 1.06.
\color{black}

\subsection{Area and Power Analysis}
\label{sec:area-power}

We used CACTI~\cite{cacti7} with 22nm process to model the power, area, and latency of the modified structures. Accordion introduces additional OB metadata in the PWC and requires a small amount of extra logic during lookup.
Our results show that the overhead is negligible: Accordion increases power consumption by only 0.4\% and area by 0.3\%, while the PWC access latency increases by 2 cycles (for the parent placement) compared to the baseline Radix design.
When we  take into account the overall performance gains of 13\% over Radix, the minimal modification to the PWC is well justified.

\subsection{Real-System Experiments}

We implemented translation structures and contiguity management policies in a modified Linux kernel and evaluated them on a real server (CloudLab c6620 node~\cite{cloudlab}).
\color{black}
\color{black}
We measured (i) full-application performance across workloads and (ii) OS-level overheads using LMBench~\cite{lmbench}.
\color{black}
All experiments use our extended kernel modules and identical hardware configurations.
Accordion's kernel modifications do not introduce meaningful overhead to Linux.
The difference between the two is 1--2\%, which is within the measurement noise.

To isolate the impact of kernel modifications on syscalls and low-level memory management, we ran the full LMBench suite on both kernels.
Across all tests, including \emph{null call}, \emph{null I/O}, \emph{fork+exec}, and \emph{context switch},
our modified kernel remains within 1\% of baseline,
and most tests differ by less than 0.3\%.
Our kernel mechanisms for contiguity-aware page table allocation have negligible
overhead.

\section{Related Work}
\label{sec:related}

A large body of prior work
tried to mitigate the address translation overheads~\cite{superpages, Bhattacharjee:2011,Basu:2013, Bhattacharjee:2010,Cox:2017,Bhattacharjee:2013:LMM, 10.1145/3503222.3507718,Pham:2012,gandhi:2014,Karakostas:2015,x86virt,OSVMs,1430629,Bhargava:2008, Barr2010TranslationCS, Ahn:2012,dall:2014, Pham:2015, Alam:2017, Yaniv:2016:HDC,Barr:2011, Ryoo:2017,Haria:2018, asap,agiletlb,morrigan, Panwar:2019,galloc2, mecpt, 9138961, ecpt, necpt,contiguitas,Bhattacharjee:2017,ducati, dmt24, utopia, victima,10764596,extmem}.
These works
rely on
alternative
page table structures, large and coalesced translation entries, and
huge page support in the OS. Earlier works~\cite{australija,ibm_power9} describe encoding size metadata in page table entries for software-managed TLBs.
ASAP \cite{asap} accelerates radix page table walks by issuing base+offset prefetches to deeper levels in parallel with the conventional walk.
Beyond increasing memory pressure with extra prefetches, ASAP depends on OS-enforced sorted virtual addresses and physically contiguous placement of an application’s entire page table hierarchy. That contiguity can require 100s of MBs or even GBs, making it difficult to sustain in practice.
ASAP could prefetch page table nodes organized under the Accordion layout.

The majority of works that exploit physical memory contiguity focus on allocating large contiguous regions to data pages~\cite{Basu:2013, gandhi:2014,Karakostas:2015, Gandhi:2016, karakostas:2016, Alverti:2020, Pham:2012,10764596,contiguitas, dmt24}.
\arch{} exploits contiguous regions to allocate \emph{page table pages}. Tailored Page Sizes \cite{tailored:2020} and  ARM's mTHP~\cite{armTHP} exploit variable-sized data pages to increase TLB reach and  (i) reduce TLB miss frequency and (ii)  reduce the cost of translation at the last level.
Accordion focuses on page table allocation, using contiguous regions to reduce the cost of page walks rather than changing the size of mapped data pages. Moreover, page table pages tend to exhibit stronger spatial locality than data pages, making contiguity particularly beneficial to exploit at this level.
However, such approaches are orthogonal and can be used together.

In coalesced MMU caches~\cite{Bhattacharjee:2013:LMM}, similar to coalesced TLBs~\cite{Pham:2012}, the page walker  scans a cache line of page table entries and, if they are consecutive, coalesces them into a larger entry in the PWC.
This coalescing offers limited gains because it caps contiguity at 32KB (8 $\times$ 4KB) at the PMD level.
\arch{}
can exploit whatever contiguity the system can provide, supporting multiple allocation sizes up to 2MB.
By making allocation sizes explicit, the page walker remains simple: it no longer needs to fetch and compare an entire cache line in the MMU, it directly retrieves only the requested entry.

\section{Conclusion}
\label{sec:conclusion}

This paper
presented Accordion, a contiguity-aware page table design that augments traditional radix-based translation.
Accordion dynamically adapts the size of page table regions to match physical memory contiguity, improving PWC locality and reducing page walk overhead.
Accordion preserves compatibility with existing hardware and OS interfaces, requiring only modest extensions to the Linux allocator and PWC.

\bibliographystyle{ACM-Reference-Format}
\bibliography{refs}

\end{document}